\documentclass[sigconf, nonacm]{acmart}

\usepackage[T1]{fontenc}
\usepackage{booktabs}
\usepackage{array}
\usepackage{graphicx}
\usepackage{listings}
\usepackage{etoolbox}
\usepackage{enumitem}

\AtBeginEnvironment{tabular}{\scriptsize}
\AtBeginEnvironment{table}{\scriptsize}
\AtBeginEnvironment{table*}{\scriptsize}
\AtBeginDocument{\microtypesetup{expansion=false}}
\AtBeginEnvironment{itemize}{%
  \setlength{\itemsep}{1pt}%
  \setlength{\parsep}{0pt}%
  \setlength{\topsep}{2pt}%
  \setlength{\partopsep}{0pt}%
}

\newcommand{\TextEER}{Text2EER}

\newcommand{\FEV}{FEV}
\newcommand{\EERRC}{EER-RC}

\newcommand\vldbdoi{XX.XX/XXX.XX}
\newcommand\vldbpages{XXX-XXX}
\newcommand\vldbvolume{20}
\newcommand\vldbissue{1}
\newcommand\vldbyear{2027}
\newcommand\vldbauthors{\authors}
\newcommand\vldbtitle{\shorttitle}
\newcommand\vldbavailabilityurl{https://anonymous.4open.science/r/Text2EER}
\newcommand\vldbpagestyle{plain}

\DeclareMathDelimiter{(}{\mathopen} {operators}{"28}{largesymbols}{"00}
\DeclareMathDelimiter{)}{\mathclose}{operators}{"29}{largesymbols}{"01}
\begin{document}
\title[Text2EER]{Text2EER: Evaluating Structural Recovery and EER Modeling Correctness [Experiment, Analysis \& Benchmark]}

\author{Ali Ansari}
\affiliation{%
  \institution{Temple}
  \city{Philadelphia}
  \state{Pennsylvania}
  \country{USA}
}
\email{ali.ansari@temple.edu}

\author{Eduard Dragut}
\affiliation{%
  \institution{Temple University}
  \city{Philadelphia}
  \state{Pennsylvania}
  \country{USA}
}
\email{edragut@temple.edu}

\begin{abstract}

Natural-language-to-Enhanced Entity--Relationship (EER) systems must both recover schema-relevant information from text and represent that information correctly using EER constructs. Existing evaluations largely conflate these two sources of error. We introduce \TextEER{}, a diagnostic benchmark that evaluates them separately through structural recovery and EER modeling correctness. \TextEER{} includes 917 schemas with controlled wording variants and 54 independently authored instructional texts, and introduces \textbf{EER Rule Compliance} (\EERRC{}), which measures whether EER properties such as keys, cardinalities, participation constraints, weak entities, and higher-order relationships are represented correctly.

Across six LLMs, strong structural recovery does not imply correct EER modeling: on the independently authored texts, schema-element recovery, measured by node F1, exceeds \EERRC{} by \(0.19\)--\(0.38\) across models. To investigate this gap, we introduce Fact-Extraction$\rightarrow$Verify (\FEV{}), which first makes recovered schema facts explicit and then verifies and refines the resulting EER graph. \FEV{} improves \EERRC{} for all six models on the independently authored texts, with comparatively small changes in structural recovery. Much of this improvement arises from making recovered facts explicit rather than from subsequent refinement. However, verification remains limited by fact recovery: the EER properties identified from extracted facts match those identified from the gold design for only \(42.6\%\) of generated schemas. Together, \TextEER{} and \FEV{} provide a diagnostic evaluation framework for distinguishing failures in fact recovery from errors in EER modeling. These results suggest that text-to-EER generation may benefit from explicit intermediate representations rather than being treated solely as an end-to-end text-to-schema mapping.

\end{abstract}



\maketitle

\pagestyle{\vldbpagestyle}
\begingroup\small\noindent\raggedright\textbf{PVLDB Reference Format:}\\
\vldbauthors. \vldbtitle. PVLDB, \vldbvolume(\vldbissue): \vldbpages, \vldbyear.\\
\href{https://doi.org/\vldbdoi}{doi:\vldbdoi}
\endgroup
\begingroup
\renewcommand\thefootnote{}\footnote{\noindent
This work is licensed under the Creative Commons BY-NC-ND 4.0 International License. Visit \url{https://creativecommons.org/licenses/by-nc-nd/4.0/} to view a copy of this license. For any use beyond those covered by this license, obtain permission by emailing \href{mailto:info@vldb.org}{info@vldb.org}. Copyright is held by the owner/author(s). Publication rights licensed to the VLDB Endowment. \\
\raggedright Proceedings of the VLDB Endowment, Vol. \vldbvolume, No. \vldbissue\ %
ISSN 2150-8097. \\
\href{https://doi.org/\vldbdoi}{doi:\vldbdoi} \\
}\addtocounter{footnote}{-1}\endgroup

\ifdefempty{\vldbavailabilityurl}{}{
\vspace{.3cm}
\begingroup\small\noindent\raggedright\textbf{PVLDB Artifact Availability:}\\
The source code, data, and/or other artifacts have been made available at \url{\vldbavailabilityurl}.
\endgroup
}

\section{Introduction}

Constructing an Enhanced Entity--Relationship (EER) schema from natural-language requirements is a core database-design task: the designer must identify the entities, attributes, and relationships described in the input and encode the constraints that govern them. Traditionally, this process is carried out manually by a database designer who interprets informal requirements and translates them into a conceptual schema. Recent work has begun to explore whether large language models (LLMs) can automate this process~\cite{wang2025schemaagent,mitra2026scribbledb}. However, the ability of LLMs to produce correct EER designs has not been systematically evaluated.

\begin{figure}[t]
\centering
\includegraphics[width=0.8\linewidth]{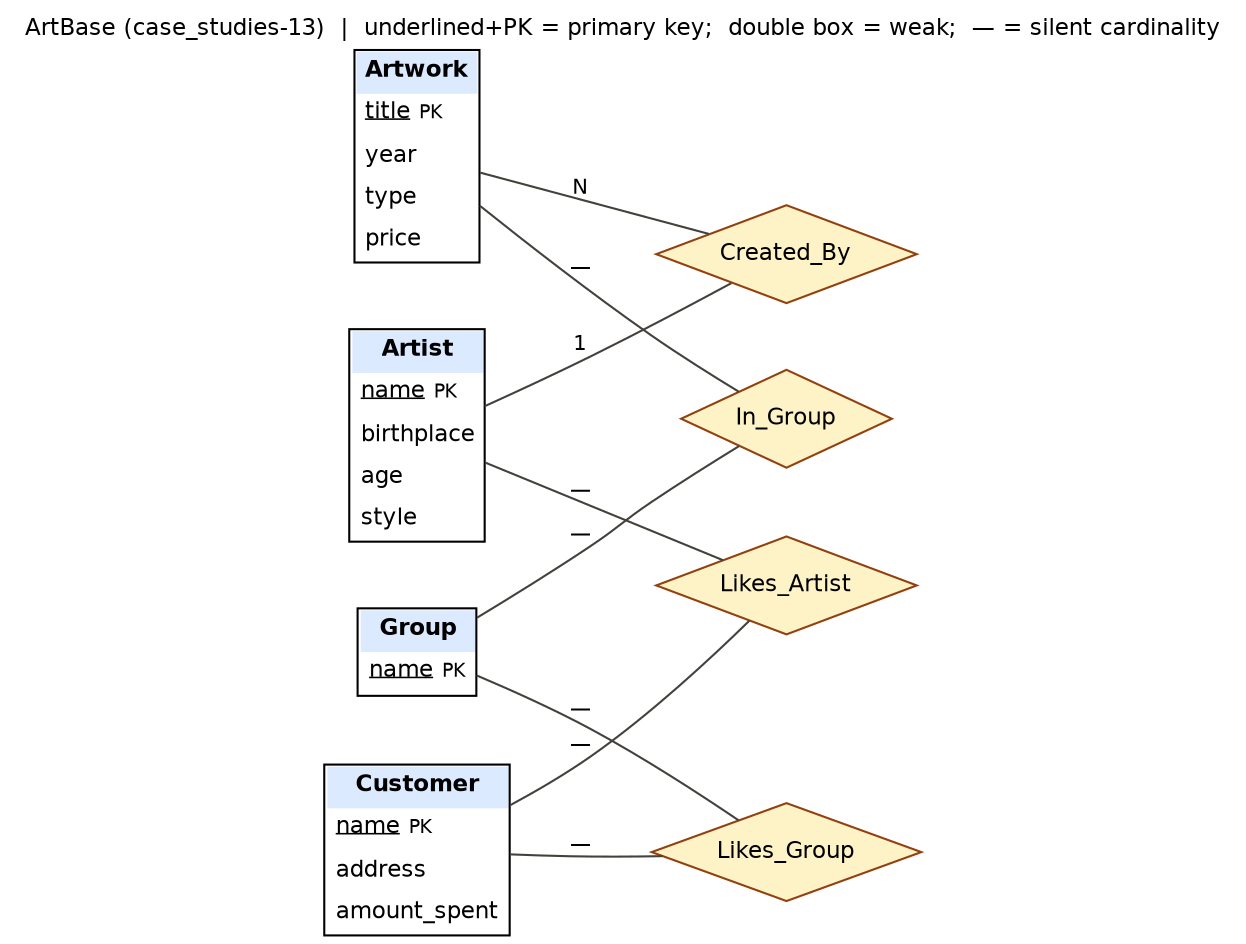}
\caption{Gold EER diagram for ArtBase, with four entities and four relationships. The online published narrative, technical and lay paraphrases, and normalized gold representation appear in Listing \ref{lst:artbase_gold}. Baseline generation recovers the full structure (node F1 \(=\) edge F1 \(=1.0\)) but achieves \EERRC{} \(=0.5\); \FEV{} raises \EERRC{} to \(1.0\) (Section~\ref{sec:walkthrough}).}
\label{fig:ex_diagram}
\end{figure}

Evaluating this capability requires more than comparing a generated schema with a reference design. Consider the ArtBase gallery schema in \autoref{fig:ex_diagram}: the text states that a piece of artwork \emph{may belong to more than one group} and that customers may like multiple artists and groups. A model may recover all four entities and their connections yet still encode these many-to-many relationships incorrectly, achieving perfect node and edge F1 while violating the EER constraints expressed in the text. Alternatively, it may omit a relationship altogether. Both outputs are incorrect, but the first reflects an EER modeling error while the second reflects a failure to recover information from the input. These errors require different remedies.

Hence, we evaluate text-to-EER generation on two complementary dimensions. \emph{Schema-structure recovery} measures if the generated design contains the expected entities, attributes, and relationships. \emph{EER modeling correctness} measures if that information is represented using the appropriate EER constructs and constraints, including cardinalities, keys, participation constraints, weak entities, and identifying relationships. Structural similarity alone can obscure this distinction: a schema may recover most expected elements while still encoding important constraints incorrectly.

To support this analysis, we introduce \textbf{\TextEER{}}, a diagnostic benchmark for text-to-EER generation. \TextEER{} combines a controlled corpus of 917 EER schemas with four wording variants and 54 independently authored texts drawn from published instructional sources. The controlled setting varies wording while holding the target schema fixed, whereas the independently authored setting evaluates naturally written database-design descriptions. We measure structural recovery using node and edge F1 and introduce \textbf{EER Rule Compliance} (\EERRC{}) to evaluate if the EER properties expressed in the input are represented correctly.

Across six LLMs, structural recovery and EER modeling correctness differ substantially. On the independently authored texts, schema-element recovery measured by node F1 exceeds \EERRC{} by \(0.19\)--\(0.38\) across models; even schemas with node F1 above \(0.8\) achieve only \(0.37\)--\(0.66\) mean \EERRC{}. Thus, recovering most expected schema elements does not imply that the resulting EER design is correct.

To investigate where these errors arise, we introduce \textbf{Fact-Extraction$\rightarrow$Verify (FEV)}, a diagnostic inference procedure that first makes the model's recovered schema-relevant facts explicit and then uses them to determine which EER properties should be verified before a single refinement step. This decomposition allows us to distinguish errors introduced during fact recovery from errors that remain during EER verification. We find that much of the improvement from \FEV{} arises when recovered facts are made explicit, while subsequent verification is limited by errors in those facts: the EER properties identified from model-generated facts and from the gold design agree exactly on only \(42.6\%\) of drafts.

These results show that text-to-EER evaluation should distinguish between recovering the information expressed in the input and representing that information correctly in the EER formalism. \TextEER{} provides the benchmark for measuring this distinction, while \FEV{} provides a diagnostic mechanism for examining where the resulting errors arise.

This paper makes the following contributions:

\begin{itemize}[leftmargin=*]
\item We distinguish between \emph{schema-structure recovery} and \emph{EER modeling correctness} for evaluating text-to-EER generation.
\item We introduce \TextEER{}, comprising a controlled \(917\times4\) wording corpus and 54 independently authored instructional texts.
\item We show that strong structural recovery does not imply correct EER modeling: schemas with node F1 above \(0.8\) achieve only \(0.37\)--\(0.66\) mean \EERRC{}.
\item We introduce Fact-Extraction$\rightarrow$Verify (FEV) to distinguish errors in fact recovery from errors in subsequent EER verification and refinement.
\item We show that verification is limited by fact recovery: EER properties identified from model-generated facts and from the gold design agree exactly on only \(42.6\%\) of drafts.
\item We evaluate whether these findings persist across external text-to-schema corpora, including RSchema, Menezes, and ScribbleDB.
\end{itemize}

\section{Preliminaries and Problem}

\subsection{EER graphs as the modeling target}

We represent an EER diagram as a typed graph $G = \left(E, R \right)$, following the conceptual-modeling vocabulary of Elmasri and Navathe~\cite{elmasri2016fundamentals} and Silberschatz, Korth, and Sudarshan~\cite{silberschatz2019database}. The representation captures entities, attributes, and keys, relationships and their cardinality and participation constraints, weak entities and identifying relationships, and ISA hierarchies \autoref{fig:eer_family_delta}. We serialize each graph as JSON so that evaluation is independent of diagram layout.

Given a natural-language requirements specification \(x\), the task is to generate an EER graph \(\hat{G}\). We evaluate \(\hat{G}\) against a gold graph \(G^\star\) after canonicalizing labels and structural representations. Canonicalization normalizes equivalent surface forms but does not introduce information absent from the generated graph.

\subsection{Two sources of error}

\begin{figure}[t]
\centering
\includegraphics[width=\linewidth]{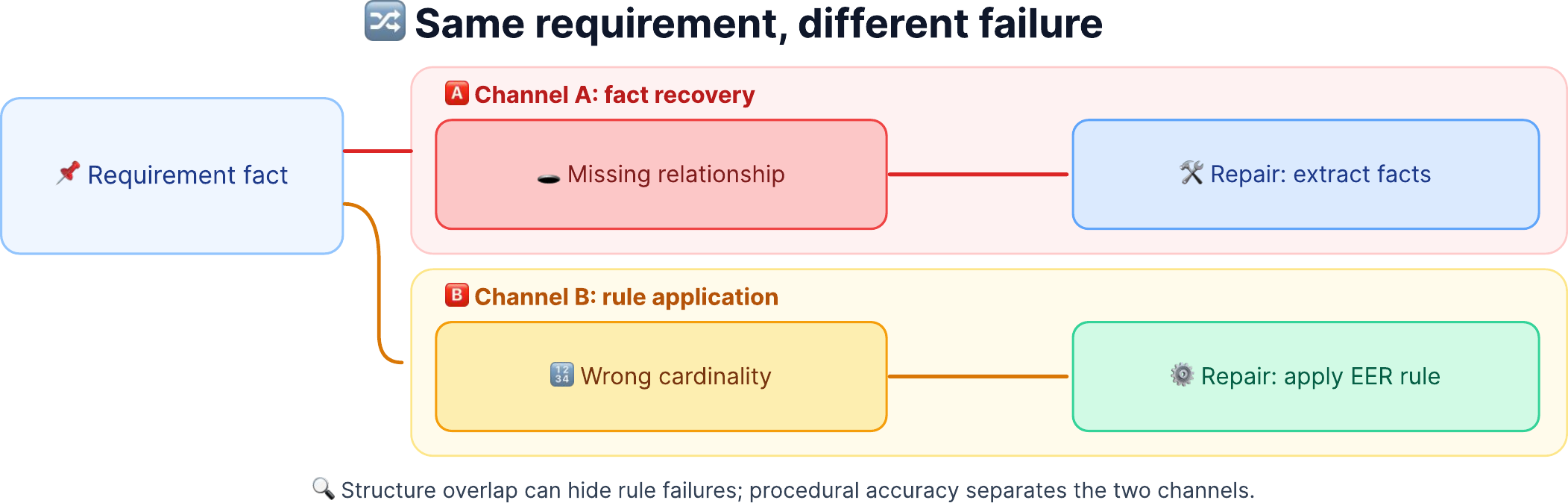}
\caption{Two sources of error in text-to-EER generation. Missing schema elements reflect failures in recovering information from the input, whereas incorrect constraints or constructs reflect errors in EER modeling.}
\label{fig:failure_channels}
\end{figure}

We distinguish two sources of error that require different forms of correction (\autoref{fig:failure_channels}):

\begin{itemize}[leftmargin=*]

    \item \textbf{Omission.} A fact explicitly stated or otherwise supported by the specification \(x\), according to the benchmark annotation protocol, is not represented in the generated graph \(\hat{G}\). Correcting this error requires recovering and representing the missing fact.

    \item \textbf{EER modeling error.} The relevant schema structure is present, but it is represented incorrectly according to the EER conventions evaluated by the benchmark. Examples include a strong entity without a primary key, an M:N association represented without an M:N relationship or an equivalent junction entity, and a weak entity without an identifying relationship. Correcting this error requires representing the corresponding EER property correctly.
\end{itemize}

Other errors can also occur, including errors in identifying entity concepts from text, unsupported schema elements, and semantically ambiguous relationships. Unsupported elements appear as extra nodes or edges and are reflected in node and edge F1; we do not define a separate error category for them.

These measures are related rather than independent. When prerequisite structure is missing, the corresponding EER property may be impossible to evaluate or may fail because of the omission rather than an incorrect modeling decision. Their disagreement is nevertheless informative: a generated graph can closely match the gold structure while still representing important EER constraints incorrectly.

We exclude cases for which the gold graph does not provide enough information to evaluate a property. For example, if a cardinality is stated in the text but the gold graph contains no cardinality annotation (\texttt{cardinality: []}), that instance is excluded from cardinality evaluation. Similarly, we treat a junction entity and an equivalent binary M:N relationship as valid representations of the same M:N constraint rather than penalizing one as a structural mismatch.

The preservation mechanism used during FEV refinement (Section \ref{sec:fev}) is not a separate source of error. It constrains refinement by preventing the removal of structure supported by the model-extracted facts; consequently, it may preserve either correct or incorrect structure when those facts themselves are imperfect.

\subsection{Evaluation objectives}
\label{sec:eval_scope}

Our primary metrics are node F1, edge F1, and \EERRC{}. Node and edge F1 compare the generated graph \(\hat{G}\) with the gold graph \(G^\star\) after label and representation canonicalization. \EERRC{} is computed for each example as the fraction of evaluable EER properties that are correctly represented, and is then averaged across examples. Properties that are not applicable to a given gold graph are excluded from both the numerator and denominator.


To examine which EER constructs contribute to the aggregate score, we additionally report results for four property families: primary keys (PK), M:N relationships, weak entities, and \(n\)-ary relationships. In Section~\ref{sec:results}, we report both a macro average across families and a frequency-weighted average. These family-level results complement the per-example \EERRC{} reported in the main evaluation.

\begin{table}[t]
\centering
\setlength{\tabcolsep}{2.2pt}

\caption{Evaluation settings and their roles. \EERRC{} evaluates the EER properties covered by \TextEER{}.}
\begin{tabular}{@{}>{\raggedright\arraybackslash}p{0.22\columnwidth}>{\raggedright\arraybackslash}p{0.70\columnwidth}@{}}
\toprule
Setting & Role \\
\midrule
Independently authored texts & Evaluation on 54 instructional texts. \EERRC{} is computed per example; primary-key, M:N, weak-entity, and \(n\)-ary results are also reported separately. \\
\addlinespace[2pt]
Controlled corpus (\(917{\times}4\)) & Tests sensitivity to wording, schema size, and difficulty while holding the target schema fixed. \\
\addlinespace[2pt]
Deployable \FEV{} & Uses extracted facts to determine which EER properties to verify and applies the preservation guard; gold information is never used during inference. \\
\addlinespace[2pt]
Gold-informed analysis & Uses the gold design to determine relevant EER properties or evaluate guard decisions; used only for analysis. \\
\addlinespace[2pt]
External corpora & Tests whether the findings persist after mapping external datasets into the \TextEER{} representation; not a native evaluation of those benchmarks. \\
\bottomrule
\end{tabular}
\label{tab:eval_scope}
\end{table}


We organize the evaluation into three parts. \textbf{Primary evaluation} compares the main generation and refinement methods across the instructional texts and models. \textbf{Mechanism analysis} examines fact recovery, family-level correction, and refinement decisions. \textbf{Transfer evaluation} tests whether the findings persist on projected versions of RSchema, Menezes, and ScribbleDB.
\section{Related Work}

Schema generation from text has a long history, but prior work has generally not evaluated the specific distinction we study here: whether a system failed to identify a schema-relevant fact in the input, or identified that fact but encoded it incorrectly in the resulting EER schema. For example, a model may fail to recover that an employee works for a department, or it may recover the relationship but assign it the wrong cardinality. These are different errors and require different forms of correction.

The ER model and subsequent EER formalisms define the constructs evaluated in this work, including entities, keys, relationships, weak entities, ISA hierarchies, and \(n\)-ary relationships~\cite{chen1976entity,elmasri2016fundamentals,silberschatz2019database,thalheim2000entity}. Earlier CASE and NLP-based approaches extracted such constructs from narrative descriptions using POS heuristics, design rules, and iterative repair~\cite{omar2004heuristic,javed2018iterative,javed2021imer}. Studies of database-design education have likewise documented recurring modeling errors~\cite{wilson1987entity,philip2007teaching,rosenthal2023modeling}. These works, however, do not separately evaluate failures to recover information from the text and failures to represent recovered information correctly in EER.

Recent LLM-based work on schema generation spans several target representations, including logical 3NF tables, SQL DDL, ER diagrams, ontologies, and populated database catalogs~\cite{wang2025schemaagent,shrimal2025parse,oyewale2026ontoekg,sadia2025squid,mitra2026scribbledb,vyas2026dia,salem2025schema,menezes2025erd}. Across these settings, evaluation typically emphasizes the quality of the final artifact, for example, structural agreement, schema validity, or downstream usability. This leaves largely unresolved the distinction central to our work: whether an error originates because a schema-relevant fact was not recovered from the input, or because that fact was recovered but encoded incorrectly in the resulting design. \TextEER{} targets EER generation specifically and evaluates these two sources of error separately through schema-structure recovery and EER modeling correctness~\cite{Overmyer2001LIDA,Wyss2001FastFDs,zhou2024dbot}.

\TextEER{} reuses instructional and web EER diagrams from our prior ERUnderstand benchmark~\cite{ansari2026erunderstand} to construct part of the controlled corpus; whereas ERUnderstand studies interpretation of existing diagrams, the present work studies their generation from text.

Related text-to-structure work has considered complementary dimensions of correctness, including claim-level coverage, structural similarity, constraint validity, and constrained generation~\cite{jin2025sysmbench,zhang2025shex,shrimal2025parse,huang2025omnistruct,liang2025spt}. These approaches motivate separating structural recovery from validity, but do not address the distinction central to our setting: whether an EER-relevant fact was missed in the input or recovered and then modeled incorrectly~\cite{Wu2023AutoGen,Liu2025SurveyText2SQL,Hong2023MetaGPT}.



Finally, FEV is related to work on LLM self-correction and verification~\cite{madaan2023selfrefine,shinn2023reflexion,gou2024critic}, as well as assertion-driven generation and constrained decoding~\cite{khattab2024dspy,singhvi2024assertions,scholak2021picard,roy2023benchclamp,wang2023grammar,geng2023grammar}. These approaches generally assume that the relevant constraints or validity conditions are already known. In our setting, the system must first recover from the input the fact that makes an EER property relevant before that property can be verified or corrected.
\section{The Text2EER Benchmark}
\label{sec:ttd}

\TextEER{} contains two complementary evaluation settings. The first is a
\emph{controlled wording} setting in which the gold EER graph is held fixed
while the corresponding text is varied across technical, lay, textbook-case,
and forum-post formulations. It contains 917 graphs and 3,668 texts and enables
controlled analysis of the effects of wording, schema size, difficulty, and EER
constructs. The second setting contains 54 independently authored texts drawn
from published instructional sources. Unlike the controlled texts, these inputs
were not generated from the gold graphs and therefore provide a more natural
evaluation of text-to-EER generation. \autoref{tab:ttd_scope} summarizes the two
settings.

The independently authored texts support evaluation of several EER constructs.
Primary keys can be evaluated for every gold graph; M:N relationships or their
junction representations occur in 63\% of the graphs, weak-entity identifying
structure in 43\%, and \(n\)-ary relationships in 30\%. Other constructs are
less consistently represented in the source material. In particular, more than
a quarter of the graphs omit binary cardinality annotations even when the
corresponding text expresses a 1:N relationship. ISA hierarchies, participation
constraints, and multivalued and composite attributes are not included
in the headline \EERRC{} score when their gold annotations are unavailable.

The controlled corpus draws on several sources. The instructional portion
contains 48 schemas from publicly available educational resources, including database textbooks, course materials, and online repositories, and the web portion contains 100 schemas from
ERUnderstand~\cite{ansari2026erunderstand}. The production portion includes
Spider schemas~\cite{yu2018spider} and six widely used databases: Sakila,
Northwind, Pagila, Chinook, AdventureWorks, and ClassicModels. We additionally
generate synthetic schemas at three difficulty levels by varying the numbers of
entities and relationships, attribute density, and the incidence of EER
constructs. All schemas are normalized into the same EER representation.

These graph-derived schemas allow us to vary the wording while holding the
target design fixed. In contrast, the independently authored texts are verbatim
excerpts from public course materials, textbook exercises, 
and open tutorials. We retain cases for which a citable source provides
both a textual description and a corresponding conceptual design. The gold EER
graph records only information supported by that source: when a primary key,
cardinality, or weak-entity designation is not available in the source design,
the corresponding field is left empty rather than inferred. Consequently, the
gold annotations favor fidelity to the source over semantic completeness. A
model that infers a plausible but unsupported constraint may receive
no credit for that inference. We did not conduct a memorization probe, so
possible contamination from publicly available instructional material remains
a threat to validity.


Across the instructional, web, and production portions of the controlled
corpus, schema size---measured as the number of entities plus
relationships---ranges from 1 to 153, with a median of 8. We group schemas into
small (\(\le 8\)), medium (9--14), large (15--29), and xlarge (\(\ge 30\))
bands. The production schemas constitute the xlarge cases. Our scale analysis
(Section \ref{sec:scale}) examines how structural recovery and EER modeling
correctness change across these bands.

\begin{table}[t]
\centering
\setlength{\tabcolsep}{2.4pt}
\caption{\TextEER{} includes two evaluation settings: controlled wording over a fixed gold schema and independently authored instructional texts. \EERRC{} is computed per example; family-level results are reported for primary keys, M:N relationships, weak entities, and \(n\)-ary relationships.}
\begin{tabular}{@{}>{\raggedright\arraybackslash}p{0.30\columnwidth}rr>{\raggedright\arraybackslash}p{0.26\columnwidth}@{}}
\toprule
Corpus slice & Gold & Texts & Role \\
\midrule
\multicolumn{4}{@{}l}{\emph{Controlled diagnostic corpus (LLM registers)}} \\
Instructional & 48 & $48{\times}4$ & Wording control \\
Web & 100 & $100{\times}4$ & Wording control \\
Production (Spider $+$ 6 DBs) & 172 & $172{\times}4$ & Scale stress test \\
Synthetic (easy/med/hard) & 597 & $597{\times}4$ & Difficulty control \\
Graph-derived subtotal & 917 & 3,668 & Same gold, varied prose \\
\midrule
\multicolumn{4}{@{}l}{\emph{Independent transfer evaluation}} \\
Published (verbatim) & 54 & 54 human-authored & Naturalistic pin \\
\midrule
\textbf{Total} & \textbf{971} & \textbf{3,722} & \\
\bottomrule
\end{tabular}
\label{tab:ttd_scope}
\end{table}

\subsection{Four Registers, One Gold}

For each graph-derived gold diagram \(G\) with a technical description \(T\), we
construct four textual formulations of the same underlying schema:

\begin{itemize}[leftmargin=*]
\item \textbf{Technical.} Project-brief prose that names entities, keys, and relationships.
\item \textbf{Lay.} Coverage-gated storytelling paraphrase of \(T\). No database jargon.
\item \textbf{Textbook-case.} Exercise-style prompt (``Construct an E/R schema \ldots'').
\item \textbf{Forum-post.} Informal help-request register.
\end{itemize}

These formulations vary only the wording; they do not introduce new gold
schemas. To reduce accidental information loss during paraphrasing, we use a
soft-coverage criterion during corpus construction (soft core-triple recall
\(\ge 0.70\), with a relative floor of \(0.85\times\) or an allowed drop of at
most \(0.08\)). This criterion is used only to construct the corpus and plays no
role during model evaluation. After at most three generation attempts, the
best available text is retained and marked accordingly.

The resulting benchmark contains 971 technical or independently authored
texts, 917 lay paraphrases, and 1,834 textbook/forum-style variants, for
3,722 texts in total.

\paragraph{Worked example: ArtBase (\texttt{case\_studies-13}).}
\autoref{fig:ex_diagram} shows the gold diagram for the ArtBase gallery
product, a published instructional case from Ramakrishnan and
Gehrke~\cite{ramakrishnan2000dbms}, rendered from the normalized gold IR
(\autoref{lst:artbase_gold}) using our Chen-style renderer. \autoref{lst:artbase_pub} gives the
verbatim textbook narrative; \autoref{lst:artbase_tech} and
\autoref{lst:artbase_lay} are coverage-gated technical and lay paraphrases of
the same design; and \autoref{lst:artbase_gold} is the normalized gold IR
stored in the artifact. The technical brief names entities, keys, and
relationship cardinalities directly; the lay version states the same M:N facts
narratively (``the same piece can sit in more than one group''). Gold leaves
\texttt{"cardinality": []} on the three M:N relationships when the source
figure omits cardinality tokens, following the same source-fidelity convention
described above. \autoref{sec:walkthrough} uses this case to illustrate a
scored \FEV{} improvement; \autoref{fig:guard_reject} and
\autoref{lst:company_pub} illustrate a guard rejection on the COMPANY pin.

\begin{lstlisting}[
  caption={Published requirement},
  label={lst:artbase_pub},
  basicstyle=\scriptsize\ttfamily,
  breaklines=true,
  breakatwhitespace=true,
  columns=fullflexible,
  xleftmargin=0pt,
  xrightmargin=0pt
]
Exercise 2.8 ... ArtBase ... Galleries keep information about artists, their names (which are unique), birthplaces, age, and style of art. For each piece of artwork, the artist, the year it was made, its unique title, its type of art, and its price must be stored. Pieces of artwork are also classified into groups ... a given piece may belong to more than one group. ... For each customer, galleries keep that person's unique name, address, total amount of dollars spent ... and the artists and groups of art that the customer tends to like.
\end{lstlisting}

\begin{lstlisting}[
  caption={Technical requirement.},
  label={lst:artbase_tech},
  basicstyle=\scriptsize\ttfamily,
  breaklines=true,
  breakatwhitespace=true,
  columns=fullflexible,
  xleftmargin=0pt,
  xrightmargin=0pt
]
The ArtBase gallery database must include four entity sets. An Artist entity stores name (unique primary key), birthplace, age, and style. An Artwork entity stores title (primary key), year, type, and price; each artwork links to exactly one artist via Created_By (N:1). A Group entity is identified by name (primary key); In_Group is many-to-many between Artwork and Group. A Customer entity stores name (primary key), address, and amount_spent; Likes_Artist and Likes_Group are many-to-many from Customer to Artist and Customer to Group.
\end{lstlisting}

\begin{lstlisting}[
  caption={Lay requirement.},
  label={lst:artbase_lay},
  basicstyle=\scriptsize\ttfamily,
  breaklines=true,
  breakatwhitespace=true,
  columns=fullflexible,
  xleftmargin=0pt,
  xrightmargin=0pt
]
When I run a gallery, I keep track of every artist by their name -- that's how I tell them apart -- plus where they were born, how old they are, and what style they work in. Each piece has its own title that never repeats, the year it was made, what kind of work it is, and what we sell it for. Every piece was made by one artist, though an artist can have many pieces. I sort pieces into groups like portraits or works by Picasso, and the same piece can sit in more than one group. Customers have a name, an address, and how much they've spent; they also have tastes and may favor certain artists or groups of art.
\end{lstlisting}

\begin{lstlisting}[caption={Gold IR JSON.},label={lst:artbase_gold}]
{
  "entities": {
    "Artist":   {"attributes": ["name","birthplace","age","style"],
                 "weak": false, "primary_keys": ["name"]},
    "Artwork":  {"attributes": ["title","year","type","price"],
                 "weak": false, "primary_keys": ["title"]},
    "Group":    {"attributes": ["name"],
                 "weak": false, "primary_keys": ["name"]},
    "Customer": {"attributes": ["name","address","amount_spent"],
                 "weak": false, "primary_keys": ["name"]}
  },
  "relationships": [
    {"name": "Created_By",    "entities": ["Artwork","Artist"],
     "cardinality": ["N","1"], "weak": false},
    {"name": "In_Group",      "entities": ["Artwork","Group"],
     "cardinality": [], "weak": false},
    {"name": "Likes_Artist",  "entities": ["Customer","Artist"],
     "cardinality": [], "weak": false},
    {"name": "Likes_Group",   "entities": ["Customer","Group"],
     "cardinality": [], "weak": false}
  ]
}
\end{lstlisting}

\begin{figure}[t]
  \centering
  \includegraphics[width=\linewidth]{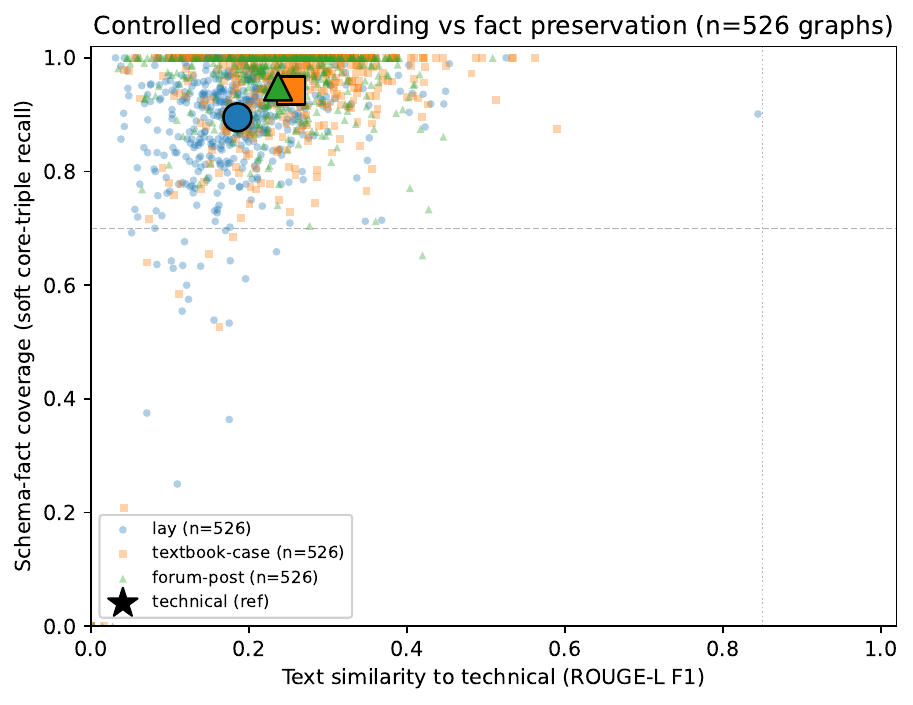}
  \caption{Wording variation versus schema-fact preservation across 526 gold diagrams. Lay, textbook-case, and forum-post variants have low textual similarity to the technical version while largely preserving the schema facts represented in the gold graph.}
  \label{fig:register_scatter}
\end{figure}

To verify that the controlled corpus varies wording while preserving the underlying schema information, we analyze the 526 gold diagrams with complete coverage across all four text variants; cases missing at least one variant are excluded from this analysis. We measure wording variation using ROUGE-L similarity to the technical version and content preservation using soft core-triple recall against the gold graph. As shown in Figure~\ref{fig:register_scatter}, the three alternative text variants are substantially reworded, with mean ROUGE-L scores of 0.19 for lay, 0.25 for textbook-case, and 0.24 for forum-post, while retaining high fact coverage, with mean soft recall between 0.90 and 0.95. Paired Wilcoxon tests confirm substantial differences in wording. Differences in fact coverage relative to the technical version are comparatively small: $-0.021$ for lay ($p < 0.001$), $+0.026$ for textbook-case (not significant), and $+0.034$ for forum-post ($p = 0.012$). Thus, the alternative text variants introduce substantial linguistic variation while largely preserving the schema information represented by the gold graph.

\subsection{Published Text Resembles Lay Wording}

\begin{figure}[t]
\centering
\includegraphics[width=\linewidth]{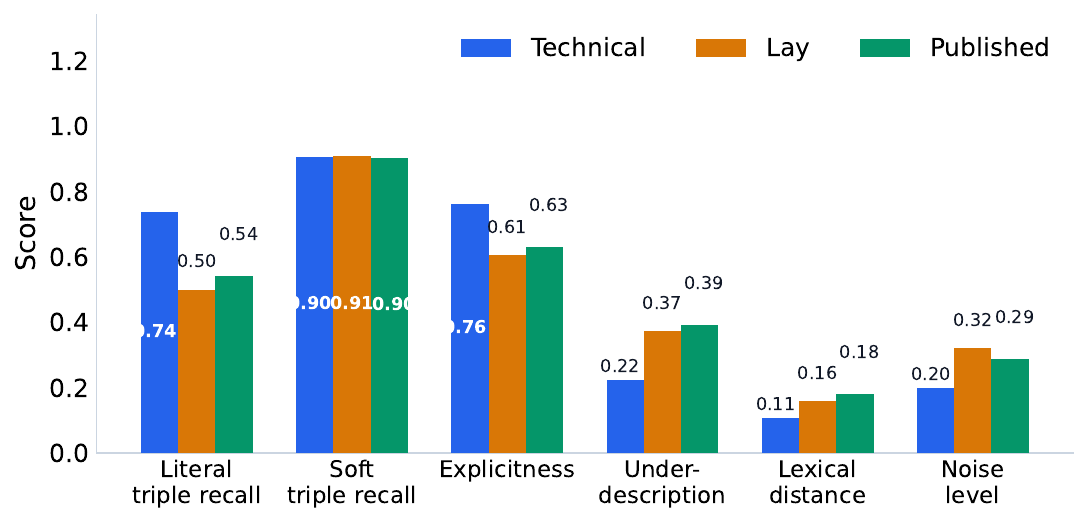}
\caption{Independently authored instructional texts more closely resemble lay paraphrases than technical descriptions in literal recall, explicitness, and under-description, while soft recall remains comparable across the three.}
\label{fig:published_lay_metrics}
\end{figure}

The independently authored texts are not generated from the gold EER graphs.
Their linguistic characteristics, however, are closer to those of the lay
paraphrases than to the technical descriptions
(\autoref{fig:published_lay_metrics}). For instructional and web sources,
technical, lay, and independently authored texts have mean literal core-triple
recall of \(0.738\), \(0.500\), and \(0.541\), respectively; explicitness of
\(0.762\), \(0.605\), and \(0.629\); under-description of \(0.222\),
\(0.374\), and \(0.391\); and soft triple recall of \(0.905\), \(0.908\),
and \(0.902\). The two evaluation settings serve complementary
purposes: the controlled corpus isolates the effect of wording while holding
the gold graph fixed, whereas the independently authored texts test whether
the same behavior persists outside generated prose.

Comparable soft coverage does not imply comparable ease of schema recovery.
Lay and independently authored texts can express the same underlying
information less explicitly than technical descriptions. The controlled corpus
allows us to measure this wording effect directly. Its instructional and web
portions contain primarily moderate-sized schemas, the production portion
provides larger schemas with up to 153 entities and relationships, and the
synthetic portion provides explicit control over schema difficulty.

\subsection{Scoring and Canonicalization}

Before evaluation, we apply deterministic canonicalization to both generated
and gold graphs. Entity and relationship labels are lowercased, separators are
removed, and simple English singularization is applied before node and edge
matching. Edge F1 compares relationship endpoints after this normalization.
We do not use embedding-based matching for the primary scores. A softer
alignment based on token Jaccard similarity, edit distance, and acronym
heuristics is used only for diagnostic analysis because disagreements under
soft matching may reflect either genuine generation errors or occasional
inconsistencies in the source-derived gold representation.

\EERRC{} is computed only over EER properties that can be evaluated from the
gold graph. Properties for which the gold provides no annotation contribute to
neither the numerator nor the denominator. During FEV inference, the model must
instead infer from its recovered facts which EER properties are relevant; the
difference between these two settings is examined in the mechanism analysis.

\section{Fact-Extraction\texorpdfstring{$\rightarrow$}{->}Verify}
\label{sec:fev}

\FEV{} is a diagnostic procedure for separating two sources of error in text-to-EER generation: failing to recover schema-relevant facts and failing to represent recovered facts correctly in EER. Stage~1 extracts structured facts from the source text. Stage~2 uses them to determine which EER properties to verify and, when needed, revises the schema once. A preservation guard decides whether to accept the revision.
The procedure does not use the gold schema during inference. Gold information is used only for evaluation and for the analysis-only comparisons described below.

\subsection{Determining what to verify}
\label{sec:activation}

The facts recovered in Stage~1 determine which EER properties are examined during verification. Let \(I(x)\) denote the facts extracted from source text \(x\), \(A(I)\) the EER properties identified as relevant from those facts, and $V(G,A)$ the violations found in the initial output graph \(G\). Verification thus follows

\[
I(x)\ \rightarrow\ A(I)\ \rightarrow\ V(G,A(I)).
\]

This dependency creates an important limitation: an EER property can be verified only if the recovered facts make that property visible. For example, if Stage~1 fails to recover that an entity is weak or that a relationship is identifying, the corresponding EER property may never be examined, even if the verifier itself could detect the violation.

To isolate this effect, we compare the deployable procedure with a gold-informed setting in which the relevant EER properties are determined from the gold schema:

\[
A(G^\star)\ \rightarrow\ V(G,A(G^\star)).
\]

The difference between the two settings measures how strongly verification is limited by fact recovery.


Given an input text \(x\), \FEV{} first extracts the schema-relevant facts \(I(x)\) and uses them to construct an initial EER graph \(G\). The extracted facts also determine which EER properties are relevant to the input. \FEV{} then verifies \(G\) with respect to those properties. If no error is detected, \(G\) is returned unchanged. Otherwise, the model is given the input text, the initial graph \(G\), and the detected error and is asked to produce a revised graph \(G'\). A preservation guard then determines whether to keep \(G'\) or retain \(G\). \autoref{alg:fev} summarizes the procedure.

\begin{figure}[t]
\centering
\fbox{\begin{minipage}{0.94\columnwidth}
\small
\textbf{Algorithm 1: Deployable \FEV{}} ($x$)\\[4pt]
1: $I \leftarrow \textsc{Fact-Extraction}(x)$\\
2: $G \leftarrow \textsc{Serialize}(I)$\\
3: $A \leftarrow \textsc{Activate}(I)$\\
4: $V \leftarrow \textsc{Check}(G, A)$\\
5: \textbf{if} $V = \emptyset$ \textbf{then return} $G$\\
6: $G' \leftarrow \textsc{Refine}(x, G, V)$\\
7: \textbf{if} $\mathrm{Guard}(G, G', I)$ \textbf{then return} $G'$ \textbf{else return} $G$
\end{minipage}}
\caption{Deployable \FEV{} procedure. Gold schemas are not used during inference.}
\label{alg:fev}
\end{figure}

Errors in Stage~1 affect both schema construction and verification. Missing facts can prevent relevant EER properties from being examined, while unsupported facts can cause irrelevant properties to be considered. Unsupported facts can also affect the preservation guard and cause a useful revision to be rejected. We examine both cases in Section \ref{sec:walkthrough}.

\subsection{Stage 1: Fact extraction}

Stage~1 uses the same source text as the baseline generation setting but does not ask the model to immediately produce a final EER schema. Instead, it asks the model to enumerate the schema-relevant facts it can recover from the text. The structured output includes entities, attributes, keys, relationships, cardinalities, participation constraints, weak entities, and identifying relationships.

The prompt instructs the model to include information needed for the EER design while avoiding unsupported information. An optional second prompt asks the model to check the extracted facts against the source text. The resulting fact representation is then converted into the initial EER graph using deterministic canonicalization.

Fact extraction is itself imperfect. The model may omit information expressed in the text or introduce unsupported information. These errors matter because the extracted facts determine both the initial EER graph and which EER properties are subsequently verified. \autoref{tab:stage1_ground} reports how often the extracted facts are judged to be supported by the source text. Most are supported, but some unsupported facts remain. As shown later for COMPANY (\autoref{fig:guard_reject}), such errors can prevent a valid revision from being accepted.

\begin{table}[t]
\centering
\setlength{\tabcolsep}{3pt}
\caption{Grounding of Stage~1 extracted facts on the independently authored texts for the open-weight models. Heuristic grounding uses deterministic span overlap; LLM grounding uses an optional Qwen~3.5 judge.}
\begin{tabular}{@{}l rr rr@{}}
\toprule
Model & Atoms & Heur.\ grounded & Heur.\ hallu. & LLM grounded \\
\midrule
Qwen  & 2428 & 0.825 & 0.175 & 0.734 \\
Llama & 1996 & 0.903 & 0.097 & 0.775 \\
Gemma &  692 & 0.900 & 0.100 & 0.668 \\
\bottomrule
\end{tabular}
\label{tab:stage1_ground}
\end{table}

We use a structured fact representation rather than a free-form rewrite because it makes explicit which information is available to the verification stage. The rewrite comparison in Section \ref{sec:baseline_fev_rewrite} tests whether additional reformulation alone provides the same benefit.

\subsection{Stage 2: Verification and refinement}

Stage~2 verifies the initial EER graph against modeling conventions drawn from standard EER references~\cite{elmasri2016fundamentals,silberschatz2019database}. During inference, the facts extracted in Stage~1 determine which EER properties are relevant and should be verified. In the gold-informed analysis, these properties are instead determined from the gold schema.

If the initial graph satisfies all selected EER properties, it is returned unchanged. Otherwise, the model receives the source text, the initial graph, and the identified violations and performs a single refinement. The revised graph is then passed to the preservation guard.

The verifier covers eight classes of EER constructs: primary keys, M:N relationships and equivalent junction representations, weak entities and identifying relationships, ISA hierarchies, participation constraints, multivalued attributes, composite attributes, and \(n\)-ary relationships. For example, strong entities require primary keys, weak entities require local discriminators and identifying relationships, and junction entities must satisfy the corresponding M:N conditions.

Accordingly, \EERRC{} measures correctness with respect to the EER properties evaluated by \TextEER{}, rather than all possible conceptual-modeling conventions. Results for individual EER constructs are reported in \autoref{fig:eer_family_delta}, and the effect of imperfect fact recovery on verification is analyzed in Section \ref{sec:activation_pr}.

\subsection{Preservation guard}

Refinement can improve \EERRC{} by correcting modeling errors, but it can also damage schema structure that was already recovered correctly. The preservation guard is designed to reduce such regressions. It compares the initial graph \(G\), the revised graph \(G'\), and the Stage~1 fact representation \(I\). A revision is rejected if it removes structure supported by both \(G\) and \(I\), or if it introduces too much unsupported structure.

Before comparison, labels are normalized by lowercasing, singularization, and separator removal, and are matched using Jaccard similarity, edit similarity, and acronym heuristics with a threshold of \(0.75\). The deployed guard permits at most two new entities, two new relationships, and a total schema-size change of two. Parameter sweeps used in the analysis are described in Section~\ref{sec:setup}.

To isolate the effect of the guard, we also consider two analysis-only settings: accepting revisions based on gold-schema F1 and accepting all revisions without a guard.

\subsection{Guard behavior: one success and one failure}
\label{sec:walkthrough}

The guard succeeds when revisions fix violations without altering structure supported by the Stage~1 inventory.

\paragraph{ArtBase success.}
\autoref{fig:ex_diagram} summarizes the intended \FEV{} path on the published
pin. The baseline draft recovers the full ArtBase skeleton (node F1
\(=1.0\), edge F1 \(=1.0\)) but fails the \texttt{mn\_junction} rule:
the text requires M:N links between artwork and groups and between customers
and artists/groups (Listing \ref{lst:artbase_pub}, \autoref{lst:artbase_lay}), yet
the initial graph does not encode those links in the junction form checked by
\EERRC{}. Stage~1 surfaces the M:N facts, activating \texttt{mn\_junction};
one refinement pass re-encodes the relationships correctly. The guard accepts
because no inventory-supported entity or relationship is deleted, and
deployable \FEV{} raises \EERRC{} from \(0.5\) to \(1.0\) without changing
structural F1. This case shows why high node and edge scores do not imply
correct EER modeling.

\begin{figure}[t]
\centering
\includegraphics[width=0.8\linewidth]{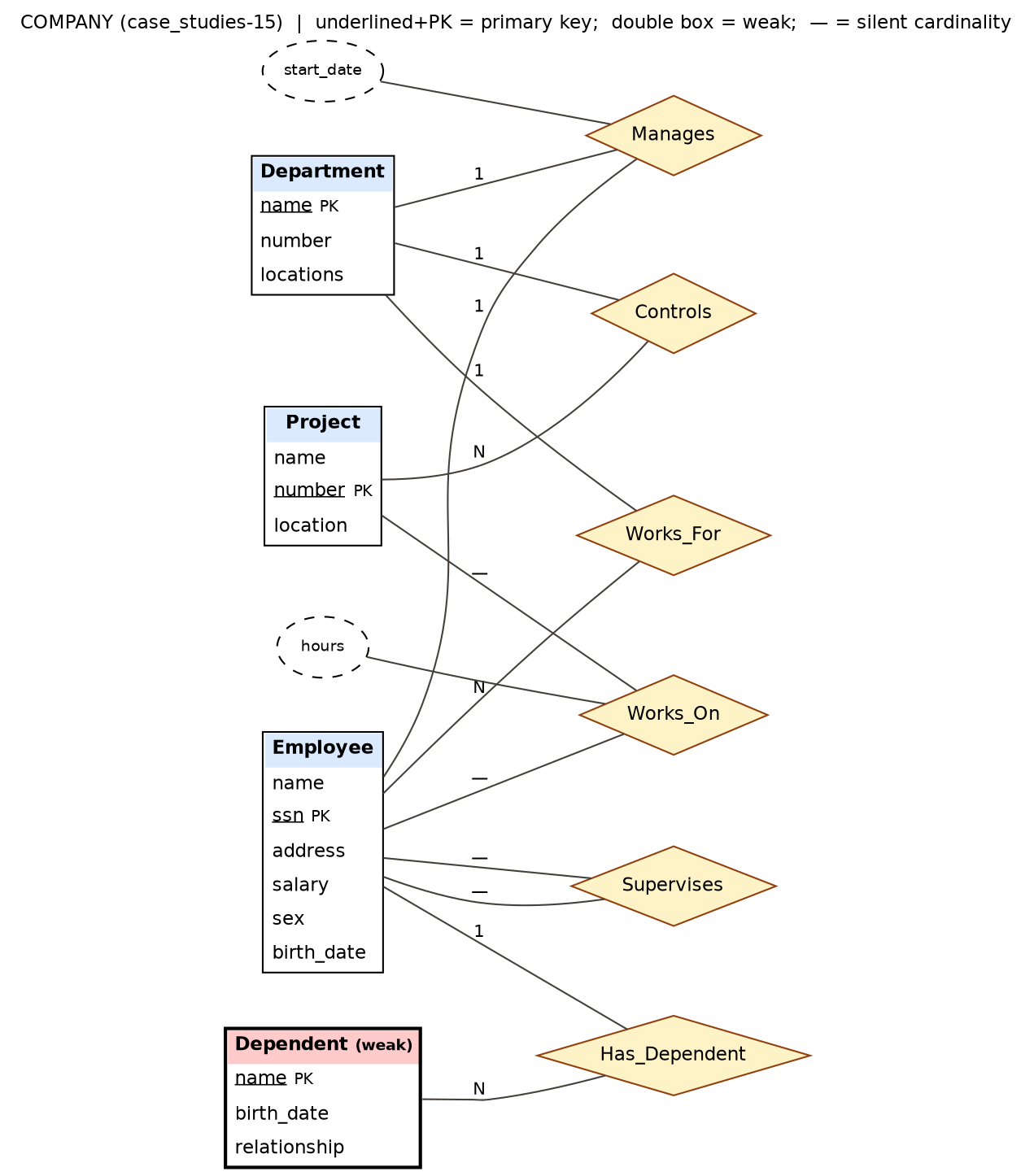}
\caption{Gold EER diagram for COMPANY, rendered from the normalized gold IR (\autoref{lst:company_gold}) using our Chen-style renderer: four entities (double box $=$ weak) and six relationships; underlined attributes are primary keys. The phrase ``company organized into departments'' in \autoref{lst:company_pub} does not introduce a \texttt{Company} entity in gold, yet Stage~1 often materializes one. The preservation guard can then reject a beneficial refinement that removes this spurious structure.}
\label{fig:guard_reject}
\end{figure}

\paragraph{COMPANY guard rejection.}
\autoref{fig:guard_reject} illustrates the opposite failure. The published
pin opens with organizational language---``Company organized into
DEPARTMENT'' (\autoref{lst:company_pub})---but the gold schema has no
\texttt{Company} entity (\autoref{lst:company_gold}). Stage~1 nevertheless
invents \texttt{Company} and \texttt{organized\_into}. The baseline draft
recovers most of the structure (node F1 \(0.889\), edge F1 \(0.909\)) but
omits a required primary key (\texttt{pk\_required} fails). Refinement
produces a gold-aligned graph with node F1 \(=1.0\), edge F1 \(=1.0\), and
\EERRC{} \(=1.0\) by removing the spurious \texttt{Company} entity and its
relationship. The guard rejects this beneficial edit because it would delete
inventory-supported structure (\texttt{Company}, \texttt{organized\_into}),
and deployable \FEV{} retains the weaker draft (\EERRC{} \(=0.667\)).

\begin{lstlisting}[
  caption={Story-relevant excerpt from the COMPANY requirement; project and supervisor details omitted.},
  label={lst:company_pub},
  basicstyle=\scriptsize\ttfamily,
  breaklines=true,
  breakatwhitespace=true,
  columns=fullflexible,
  xleftmargin=0pt,
  xrightmargin=0pt
]
Construct an ER Diagram for Company having following details:
Company organized into DEPARTMENT. Each department has unique name and may have several locations.
Company's EMPLOYEE name, ssno, address, salary, sex and birth date are recorded. An employee is assigned to one department.
Employee's DEPENDENT are tracked for health insurance purposes (dependent name, birthdate, relationship to employee).
\end{lstlisting}

\begin{lstlisting}[caption={Gold IR JSON.},label={lst:company_gold}]
{
  "entities": {
    "Employee":   {"attributes": ["name","ssn","address","salary","sex","birth_date"],
                   "weak": false, "primary_keys": ["ssn"]},
    "Department": {"attributes": ["name","number","locations"],
                   "weak": false, "primary_keys": ["name"]},
    "Project":    {"attributes": ["name","number","location"],
                   "weak": false, "primary_keys": ["number"]},
    "Dependent":  {"attributes": ["name","birth_date","relationship"],
                   "weak": true,  "primary_keys": ["name"]}
  },
  "relationships": [
    {"name": "Works_For",     "entities": ["Employee","Department"],
     "cardinality": ["N","1"], "weak": false},
    {"name": "Manages",       "entities": ["Employee","Department"],
     "attributes": ["start_date"], "cardinality": ["1","1"], "weak": false},
    {"name": "Controls",      "entities": ["Department","Project"],
     "cardinality": ["1","N"], "weak": false},
    {"name": "Works_On",      "entities": ["Employee","Project"],
     "attributes": ["hours"], "cardinality": [], "weak": false},
    {"name": "Supervises",    "entities": ["Employee","Employee"],
     "cardinality": [], "weak": false},
    {"name": "Has_Dependent", "entities": ["Employee","Dependent"],
     "cardinality": ["1","N"], "weak": false}
  ]
}
\end{lstlisting}

The two walkthroughs illustrate the tradeoff introduced by the guard:
preserving recovered structure can prevent harmful revisions, but errors in
the fact representation can also block beneficial ones.

\subsection{Prompt interface}

Stage~1 asks the model to produce a structured JSON representation of the schema-relevant facts in the source text, including entities, attributes, keys, relationships, cardinality, and participation. An optional self-check asks the model to compare the extracted facts with the source text and identify unsupported information.

Stage~2 provides the source text, the initial EER graph, and the detected violations, and allows at most one revision. Gold-schema information is never included in the prompt. We use the model for refinement rather than reconstructing the schema deterministically from the Stage~1 facts, allowing the revision step to recover information that may have been missed during fact extraction. Full prompt templates are provided with the released code.

\section{Experimental Setup}
\label{sec:setup}

We evaluate Baseline, Fact-Extraction, and \FEV{} on three closed models---GPT-5.5, Gemini~3.7~Flash, and Claude Sonnet~4.5---and three open-weight models---Llama~3.1~8B, Qwen~3.5~35B, and Gemma~3~27B. Open-weight models are run with Ollama on four NVIDIA A100 GPUs; closed models are accessed through their vendor APIs. We additionally report Baseline results for GPT-OSS-20B. Prompts, decoding parameters, random seeds, and model access dates are provided in the released artifact. Gold information is never included in fact-extraction or refinement prompts.

\EERRC{} is computed per example over the EER properties that can be evaluated from the corresponding gold graph. The aggregate score includes the four property families analyzed separately in \autoref{fig:eer_family_delta}---primary keys, M:N relationships, weak entities, and \(n\)-ary relationships---together with supported attribute and hierarchy properties when applicable.

We record token usage, latency, and model outputs for all experiments. For GPT-5.5, mean usage increases from 708 input and 3,993 output tokens for Baseline to 2,130 input and 7,297 output tokens for \FEV{}, corresponding to approximately \$0.041 and \$0.076 per example. Self-Consistency@3 costs approximately \$0.117 per example.

During \FEV{}, the facts extracted in Stage~1 determine which EER properties are verified, and the preservation guard determines whether a revision is retained. Gold information is used only for evaluation and for the gold-informed analyses described in Section~\ref{sec:activation_pr}.

\paragraph{Gold-induced query coverage.}
For RQ6, we derive information needs \(Q(G^\star)\) from the gold graph, including entities, annotated attributes and keys, join paths, and applicable EER properties. After the fixed EER-to-relational mapping, we measure \emph{answerability}, which requires the necessary entities, attributes, and paths to be present, and \emph{semantic support}, which additionally requires the associated EER properties to be represented correctly.

\paragraph{Baselines.}
The primary comparison holds the generator fixed and varies the inference procedure: Baseline, Fact-Extraction, and \FEV{}. We also evaluate Self-Consistency@3 and constrained MAP, and include an adapted SchemaAgent pipeline~\cite{wang2025schemaagent} for comparison. The goal is to determine whether explicit fact recovery and subsequent verification improve the same generator, rather than to rank models by their baseline performance.

\paragraph{Inference and scoring.}

Each primary result uses one run per input with fixed prompts and deterministic canonicalization. Node and edge F1 use exact matching after canonicalization; soft matching is used only for diagnostic analysis~\cite{cai2013smatch,bunke1997graph,garg2026text2arch}. We report paired means with paired bootstrap 95\% confidence intervals as the primary measure of improvement. For Baseline versus \FEV{}, we additionally report the Wilcoxon signed-rank test~\cite{wilcoxon1945individual} as a nonparametric test of paired differences. Zero-difference pairs are omitted following the standard signed-rank procedure. Differences in node or edge F1 are not treated as improvements when their confidence intervals include zero.

Prompts and guard thresholds are not tuned on the independently authored instructional texts. The guard uses a label-matching threshold of \(0.75\) and permits at most two new entities or relationships. A gold-informed sensitivity analysis over thresholds \(0.60\)--\(0.80\) and new-element budgets 1--3 yields \EERRC{} between \(0.708\) and \(0.732\). Removing the optional Stage~1 self-check reduces node F1 by \(0.026\), edge F1 by \(0.023\), and \EERRC{} by \(0.030\). Self-Consistency@3 uses temperature \(0.7\) with three samples; constrained MAP selects among cached candidates using the same verifier.

\section{Results}
\label{sec:results}

We use \FEV{} to diagnose where text-to-EER generation fails and whether explicit fact recovery improves EER modeling. We organize the evaluation around six research questions:

{\raggedright\sloppy
\begin{itemize}[leftmargin=*]
    \item \textbf{RQ1} (Section~\ref{sec:published_vs_generated}):
    Does the separation between structural recovery and EER modeling correctness persist on independently authored texts?
    \item \textbf{RQ2} (Section~\ref{sec:baseline_fev_rewrite}):
    How much of the \FEV{} improvement comes from fact extraction versus subsequent verification and refinement?
    \item \textbf{RQ3} (Section~\ref{sec:activation_pr}):
    How does imperfect fact recovery limit verification?
    \item \textbf{RQ4} (Section~\ref{sec:how_fev_helps}):
    Which EER constructs benefit from refinement, and when can refinement introduce errors?
    \item \textbf{RQ5} (Section~\ref{sec:external_transfer}):
    Do the same findings persist on external corpora?
    \item \textbf{RQ6} (Section~\ref{sec:query_coverage}):
    Do EER modeling errors affect downstream query coverage?
\end{itemize}
}

We evaluate four stages: \textbf{Baseline} (\(D\)), \textbf{Fact-Extraction} (\(E\)), \textbf{Unguarded refine} (\(U\)), and guarded \textbf{\FEV{}} (\(F\)). Gold-informed settings are used only for analysis. We report
\(\Delta_{\text{repr}}=E-D\),
\(\Delta_{\text{ref}}=U-E\), and
\(\Delta_{\text{guard}}=F-U\).
Gold information is never used by \(D\), \(E\), \(U\), or \(F\).

\subsection{RQ1: Structural recovery does not imply EER modeling correctness}
\label{sec:published_vs_generated}

\autoref{tab:data_comparison} shows a consistent separation between structural recovery and EER modeling correctness. On the controlled corpus (\autoref{tab:scale_baseline}), pooled node F1 exceeds pooled \EERRC{} by \(0.29\). Across all models and both text sources in \autoref{tab:data_comparison}, node F1 exceeds \EERRC{} by \(0.19\)--\(0.38\). Models can therefore recover much of the expected schema structure while still representing important EER properties incorrectly.

The separation also persists under wording variation. On matched paraphrases, lay wording reduces node and edge F1
(\(\Delta_{\text{node}}\in[-0.24,-0.15]\),
\(\Delta_{\text{edge}}\in[-0.35,-0.24]\)),
while \EERRC{} changes comparatively little. Structural recovery and EER modeling correctness therefore capture different aspects of performance.

\begin{table}[t]
\centering
\setlength{\tabcolsep}{2pt}
\caption{Baseline performance on independently authored texts and graph-derived technical texts. Node F1 remains substantially higher than \EERRC{} across both settings.}
\begin{tabular}{@{}lrrrrrr@{}}
\toprule
 & \multicolumn{3}{c}{Published} & \multicolumn{3}{c}{Generated} \\
\cmidrule(lr){2-4}\cmidrule(lr){5-7}
Model & Node & Edge & RC & Node & Edge & RC \\
\midrule
GPT-5.5 & 0.778 & 0.577 & \textbf{0.536} & 0.781 & 0.607 & 0.537 \\
Qwen    & 0.750 & 0.565 & 0.369 & 0.794 & 0.615 & 0.514 \\
Llama   & 0.776 & 0.534 & 0.511 & 0.772 & 0.581 & 0.486 \\
Gemini  & 0.755 & 0.556 & 0.391 & 0.781 & 0.603 & 0.495 \\
Claude  & 0.706 & 0.494 & 0.516 & 0.810 & 0.475 & \textbf{0.573} \\
Gemma   & 0.684 & 0.516 & 0.385 & 0.848 & 0.624 & 0.514 \\
\bottomrule
\end{tabular}
\label{tab:data_comparison}
\end{table}

\subsection{RQ2: Where does the \FEV{} improvement come from?}
\label{sec:baseline_fev_rewrite}

\begin{figure}[t]
\centering
\includegraphics[width=\linewidth]{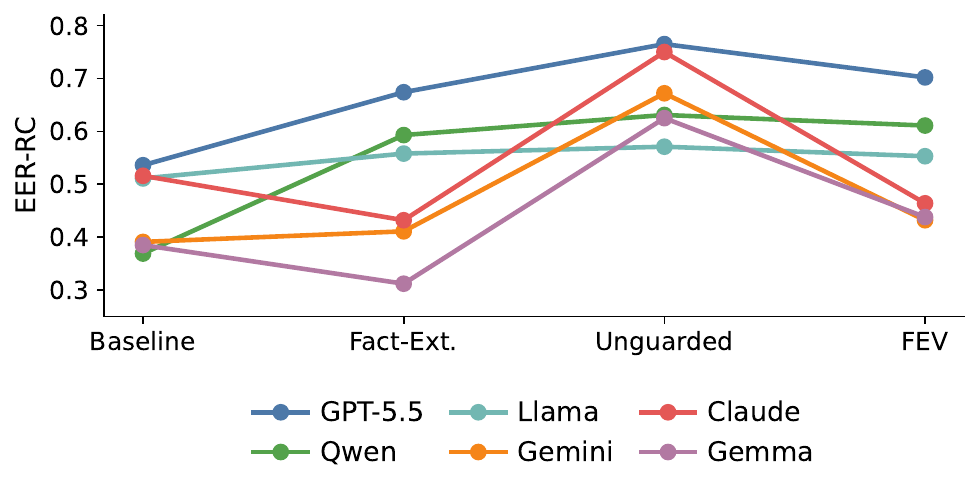}
\caption{\EERRC{} across four inference stages on the 54 independently authored texts: Baseline (\(D\)), Fact-Extraction (\(E\)), unguarded refinement (\(U\)), and guarded \FEV{} (\(F\)).}
\label{fig:four_stage}
\end{figure}

Much of the \FEV{} improvement occurs when recovered facts are first made explicit. For Qwen, \(\Delta_{\text{repr}}\) accounts for approximately \(93\%\) of the Baseline-to-\FEV{} increase in \EERRC{} (\autoref{fig:four_stage}). The effect varies across models: fact extraction can omit or introduce information, and the guard can reject otherwise beneficial revisions.

Changes in node and edge F1 are comparatively small (\autoref{tab:inference_alts}). Thus, \FEV{} primarily improves how recovered information is represented rather than how much schema structure is recovered.

\begin{table}[t]
\centering
\setlength{\tabcolsep}{2.2pt}
\caption{\EERRC{} across the four inference stages and the corresponding stage-wise changes on the 54 independently authored texts.}
\begin{tabular}{@{}l rrrr rrr@{}}
\toprule
 & \multicolumn{4}{c}{\EERRC{}} & \multicolumn{3}{c}{$\Delta$} \\
\cmidrule(lr){2-5}\cmidrule(lr){6-8}
Model & $D$ & $E$ & $U$ & $F$ & repr & ref & guard \\
\midrule
GPT-5.5 & 0.536 & 0.674 & 0.765 & 0.702 & $+0.138$ & $+0.091$ & $-0.063$ \\
Qwen    & 0.369 & 0.593 & 0.631 & 0.611 & $+0.224$ & $+0.038$ & $-0.020$ \\
Llama   & 0.511 & 0.558 & 0.571 & 0.583 & $+0.047$ & $+0.013$ & $+0.012$ \\
Gemini  & 0.391 & 0.411 & 0.672 & 0.432 & $+0.020$ & $+0.261$ & $-0.240$ \\
Claude  & 0.516 & 0.432 & 0.750 & 0.698 & $-0.084$ & $+0.318$ & $-0.052$ \\
Gemma   & 0.385 & 0.312 & 0.625 & 0.438 & $-0.073$ & $+0.313$ & $-0.187$ \\
\bottomrule
\end{tabular}
\label{tab:four_stage_delta}
\end{table}

We also test whether the improvement can be explained by additional inference-time computation alone. \FEV{} improves \EERRC{} for all six models (\autoref{tab:inference_alts}). For GPT-5.5, prose rewriting reduces \EERRC{}, while Self-Consistency@3 and constrained MAP both underperform the single-pass baseline. These comparisons suggest that the benefit comes from explicitly representing schema-relevant facts rather than from additional sampling or rewriting alone.

\begin{table}[t]
\centering
\setlength{\tabcolsep}{3pt}
\caption{Baseline and guarded \FEV{} performance on the 54 independently authored texts. \FEV{} improves \EERRC{} across all six models.}
\begin{tabular}{@{}l rrr rrr r@{}}
\toprule
 & \multicolumn{3}{c}{Baseline} & \multicolumn{3}{c}{FEV} & \\
\cmidrule(lr){2-4}\cmidrule(lr){5-7}
Model & Node & Edge & RC & Node & Edge & RC & $\Delta_{\text{RC}}$ \\
\midrule
GPT-5.5 & 0.778 & 0.577 & 0.536 & 0.800 & 0.600 & \textbf{0.702} & $+0.167$ \\
Qwen    & 0.750 & 0.565 & 0.369 & 0.752 & 0.600 & \textbf{0.611} & $\mathbf{+0.242}$ \\
Llama   & 0.776 & 0.534 & 0.511 & 0.816 & 0.590 & \textbf{0.583} & $+0.072$ \\
Gemini  & 0.755 & 0.556 & 0.391 & 0.670 & 0.533 & \textbf{0.432} & $+0.042$ \\
Claude  & 0.706 & 0.494 & 0.516 & 0.723 & 0.534 & \textbf{0.698} & $+0.182$ \\
Gemma   & 0.684 & 0.516 & 0.385 & 0.620 & 0.495 & \textbf{0.438} & $+0.052$ \\
\bottomrule
\end{tabular}
\label{tab:inference_alts}
\vspace{0pt}
\end{table}

\subsection{RQ3: Verification is limited by fact recovery}
\label{sec:activation_pr}

Verification can examine only EER properties identified from the facts recovered in Stage~1. As shown in \autoref{tab:activation}, these properties have relatively high recall but lower precision with respect to those identified from the gold design. Fact extraction therefore both misses relevant information and introduces unsupported information.

The EER properties identified from extracted facts and from the gold design agree exactly on only 42.6\% of drafts, with mean Jaccard similarity \(0.53\). When the relevant properties are instead determined from the gold design, verification yields substantially higher \EERRC{} (e.g., \(0.821\) for GPT-5.5 and \(0.852\) for Gemini). This shows that imperfect fact recovery substantially limits subsequent verification, although it does not imply that verification is error-free when the relevant properties are known.

\begin{figure*}[t]
\centering
\includegraphics[width=\linewidth]{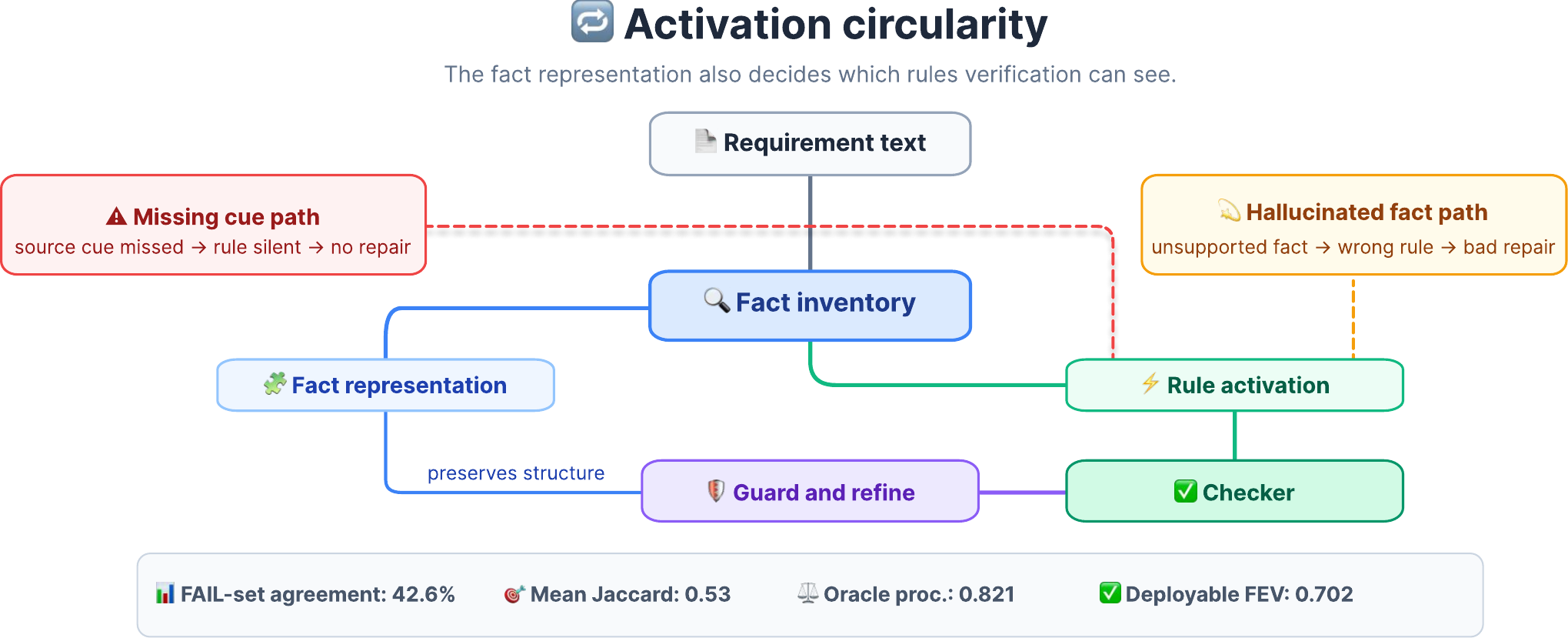}
\caption{Dependence of verification on fact recovery. Missing facts can prevent relevant EER properties from being checked, while unsupported facts can trigger unnecessary checks or revisions.}
\label{fig:activation_circularity}
\end{figure*}

\autoref{fig:activation_circularity} summarizes this dependency. Missing facts can prevent relevant EER properties from being checked, while unsupported facts can cause irrelevant properties to be considered. In the three open-weight models we audited, approximately two-thirds to three-quarters of extracted facts were judged to be supported by the source text.

\begin{table}[t]
\centering
\setlength{\tabcolsep}{3pt}
\caption{Precision, recall, and \(F_1\) of EER properties inferred from extracted facts relative to the gold design.}
\begin{tabular}{@{}lrrr@{}}
\toprule
Model & $P$ & $R$ & $F_1$ \\
\midrule
GPT-5.5 & \textbf{0.54} & 0.85 & \textbf{0.66} \\
Qwen    & 0.51 & 0.73 & 0.60 \\
Llama   & 0.51 & 0.70 & 0.59 \\
Gemini  & 0.44 & \textbf{0.89} & 0.59 \\
Claude  & 0.42 & 0.83 & 0.56 \\
Gemma   & 0.38 & 0.73 & 0.50 \\
\bottomrule
\end{tabular}
\label{tab:activation}
\end{table}

\subsection{RQ4: Refinement effects vary across EER constructs}
\label{sec:how_fev_helps}

\begin{figure}[t]
\centering
\includegraphics[width=\linewidth]{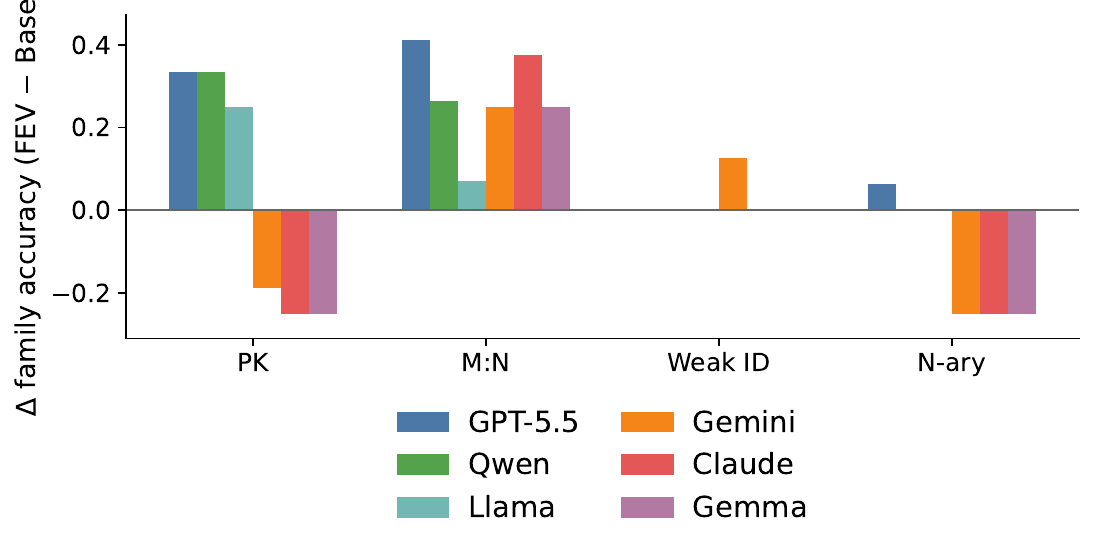}
\caption{Change in \EERRC{} from Baseline to \FEV{} by EER construct. Primary-key and M:N modeling often improve, while \(n\)-ary relationships regress for several models.}
\label{fig:eer_family_delta}
\end{figure}

\autoref{fig:eer_family_delta} shows that \FEV{} does not improve all EER constructs uniformly. Primary-key modeling improves for GPT-5.5, Qwen, and Llama, whereas Gemini, Claude, and Gemma lose primary-key accuracy despite improvements on M:N relationships. Weak-entity structure changes little. The clearest negative result occurs for \(n\)-ary relationships: three models regress when refinement decomposes valid higher-order relationships into binary ones. Making relevant facts explicit can therefore facilitate verification without guaranteeing a correct revision.

\begin{figure}[t]
\centering
\includegraphics[width=\linewidth]{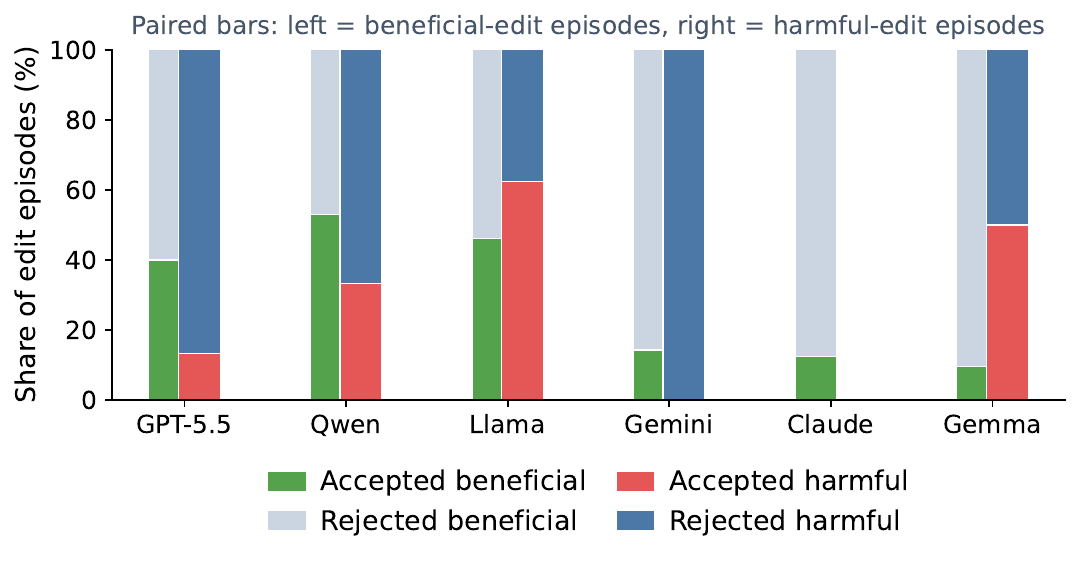}
\caption{Preservation-guard decisions for beneficial and harmful revisions on the 54 independently authored texts.}
\label{fig:guard_2x2}
\end{figure}

The preservation guard reduces some harmful revisions but also rejects beneficial ones (\autoref{fig:guard_2x2}). Its effectiveness varies across models, reflecting a tradeoff between allowing corrections and preserving already correct structure.

\paragraph{Case studies.}
One example illustrates a successful correction: refinement adds a missing primary key while preserving the surrounding schema structure. The COMPANY example illustrates the opposite behavior. The initial graph recovers most of the structure but omits a required primary key. Although refinement produces a correct graph, unsupported Stage~1 facts cause the guard to reject it. Thus, fact-extraction errors can prevent otherwise valid corrections.

\subsection{The gap persists with schema size}
\label{sec:scale}

\begin{figure}[t]
\centering
\includegraphics[width=0.7\linewidth]{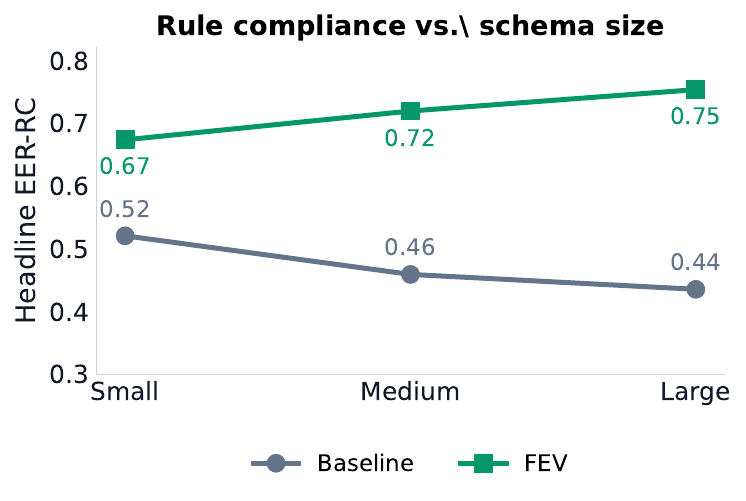}
\caption{\EERRC{} by gold-schema size on the controlled corpus.}
\label{fig:scale_compliance}
\end{figure}

The distinction between structural recovery and EER modeling correctness also persists as schemas become larger. Across pooled baseline runs, \EERRC{} decreases from \(0.521\) on small schemas to \(0.459\) on medium schemas and \(0.436\) on large schemas, while node F1 remains comparatively stable at \(0.787\), \(0.765\), and \(0.813\), respectively (\autoref{tab:scale_baseline}, \autoref{fig:scale_compliance}). The trend varies across models; Llama shows the strongest negative correlation between schema size and \EERRC{} (\(r=-0.157\)).

\FEV{} improves \EERRC{} by \(+0.203\), \(+0.149\), and \(+0.261\) across the observed small, medium, and large size bands, respectively. Because model and source coverage differ across bands, these values are descriptive rather than evidence of monotonic scaling. They nevertheless show that the benefit is not restricted to small schemas.

\paragraph{Lay wording.}
On lay variants of the controlled corpus, \FEV{} improves \EERRC{} for five of six models (\autoref{tab:fev_lay_controlled}), with Qwen showing the largest gain (\(+0.238\)); Llama is the only regression. On the independently authored instructional texts, \FEV{} improves all six models (\autoref{tab:fev_lay_corpus}). The improvement is therefore not limited to technical wording.

\begin{table}[t]
\centering
\setlength{\tabcolsep}{3pt}
\footnotesize
\caption{Baseline and \FEV{} \EERRC{} on the independently authored instructional texts.}
\begin{tabular}{@{}l rrr@{}}
\toprule
Model & Baseline RC & FEV RC & $\Delta$ RC \\
\midrule
GPT-5.5 & 0.536 & \textbf{0.702} & $+0.167$ \\
Qwen    & 0.369 & \textbf{0.611} & $\mathbf{+0.242}$ \\
Llama   & 0.511 & \textbf{0.583} & $+0.072$ \\
Gemini  & 0.546 & \textbf{0.559} & $+0.012$ \\
Claude  & 0.559 & \textbf{0.615} & $+0.056$ \\
Gemma   & 0.385 & \textbf{0.438} & $+0.052$ \\
\bottomrule
\end{tabular}
\label{tab:fev_lay_corpus}
\end{table}

\begin{table}[t]
\centering
\setlength{\tabcolsep}{3pt}
\footnotesize
\caption{Baseline and \FEV{} \EERRC{} on lay variants of the controlled corpus.}
\begin{tabular}{@{}l rrr@{}}
\toprule
Model & Baseline RC & FEV RC & $\Delta$ RC \\
\midrule
GPT-5.5 & 0.449 & \textbf{0.608} & $+0.159$ \\
Qwen    & 0.408 & \textbf{0.647} & $\mathbf{+0.238}$ \\
Llama   & 0.318 & 0.283 & $-0.035$ \\
Gemini  & 0.491 & \textbf{0.546} & $+0.055$ \\
Claude  & 0.513 & \textbf{0.640} & $+0.127$ \\
Gemma   & 0.417 & \textbf{0.640} & $+0.223$ \\
\bottomrule
\end{tabular}
\label{tab:fev_lay_controlled}
\end{table}

\begin{table}[t]
\centering
\setlength{\tabcolsep}{3pt}
\footnotesize
\caption{Baseline structural recovery and \EERRC{} by gold-schema size on the controlled corpus.}
\begin{tabular}{@{}l rrr@{}}
\toprule
Band & Node F1 & Edge F1 & RC \\
\midrule
Small  & 0.787 & 0.622 & 0.521 \\
Medium & 0.765 & 0.602 & 0.459 \\
Large  & 0.813 & 0.593 & 0.436 \\
\bottomrule
\end{tabular}
\label{tab:scale_baseline}
\end{table}

\subsection{RQ5: Do the findings persist on external corpora?}
\label{sec:external_transfer}

To test whether the observed behavior is specific to \TextEER{} or to our benchmark construction, we transfer the analysis to three independently constructed corpora: RSchema, Menezes, and ScribbleDB. We map their gold annotations into the \TextEER{} representation and apply the same deployable \FEV{} procedure with Gemini, without retraining or corpus-specific adaptation. \FEV{} improves \EERRC{} on all three corpora (\autoref{tab:external_fev}). The consistency of the improvement across different sources provides evidence that the benefit of making explicit structural facts available before rule verification is not confined to the controlled \TextEER{} setting.

The transfer is important because these corpora were not constructed to produce the wording-controlled cases used in our main evaluation. Thus, the result tests whether the diagnostic pattern survives a change in the underlying data rather than only a change in model or prompt. In particular, the same separation between recovering structural content and satisfying EER-specific rules remains observable when the gold structures originate from external datasets.

These results are diagnostic transfers rather than native benchmark evaluations. All three corpora are projected into the common \TextEER{} representation and evaluated with the same checker and \FEV{} procedure; therefore, the reported \EERRC{} values are not directly comparable with scores reported for the original benchmark tasks. The result supports cross-corpus persistence of the intervention, not equivalence to the original task definitions.

\begin{table}[t]
\centering
\setlength{\tabcolsep}{3pt}
\caption{Baseline and \FEV{} \EERRC{} after mapping three external corpora to \TextEER{}. Results use Gemini and are not native benchmark evaluations.}
\begin{tabular}{@{}llcc@{}}
\toprule
Corpus & Gold mapped as & Baseline RC & FEV RC \\
\midrule
RSchema & logical $\rightarrow$ EER & 0.339 & \textbf{0.571} \\
Menezes & student ERD & 0.269 & \textbf{0.635} \\
ScribbleDB & physical catalog & 0.312 & \textbf{0.458} \\
\bottomrule
\end{tabular}
\label{tab:external_fev}
\end{table}

\subsection{RQ6: EER modeling errors affect downstream query coverage}
\label{sec:query_coverage}

We evaluate gold-derived information needs \(Q(G^\star)\) against each generated graph after deterministic EER-to-relational mapping. \FEV{} primarily corrects EER properties on paths that are already structurally present rather than recovering missing paths. For example, the rate of paths with incorrect associated constraints decreases from \(0.056\) to \(0.032\) for GPT-5.5 and from \(0.073\) to \(0.040\) for Qwen, while overall answerability changes by less than \(0.02\) for five of six models. Thus, downstream answerability depends primarily on structural recovery, while correct EER modeling determines the recovered paths preserve the intended semantics.

\section{Discussion}

Our results support a simple distinction: text-to-EER generation requires both recovering schema-relevant facts from the input and representing those facts correctly using EER constructs. Structural similarity alone does not distinguish these sources of error, whereas \EERRC{} provides a complementary measure of EER modeling correctness.

\paragraph{Explicit fact recovery is useful but model-dependent.}
Making schema-relevant facts explicit before verification produces substantial gains for several models, but the effect is not uniform. On the independently authored texts, \FEV{} improves \EERRC{} for all six models, although Fact-Extraction alone can reduce performance for some of them. The controlled lay variants show similar variability, with five of six models improving under \FEV{}. Explicit fact recovery therefore helps only to the extent that the extracted facts remain faithful to the source text.

\paragraph{Fact-recovery errors limit verification.}
The facts extracted in Stage~1 determine which EER properties are subsequently verified. Omitted facts can therefore prevent relevant properties from being checked, while unsupported facts can trigger unnecessary checks or revisions. The gold-informed analysis makes this limitation visible: the EER properties identified from extracted facts match those identified from the gold design for only \(42.6\%\) of generated schemas, with mean Jaccard similarity \(0.53\). Verification therefore inherits errors introduced during fact recovery. The COMPANY example (\autoref{fig:guard_reject}) further shows that unsupported Stage~1 facts can cause the preservation guard to reject an otherwise correct refinement (\autoref{sec:walkthrough}).

\paragraph{The preservation guard trades improvement for stability.}
Refinement can correct EER modeling errors but can also damage structure that was already correct. The preservation guard reduces this risk, although it sometimes rejects beneficial revisions. For GPT-5.5, for example, unguarded refinement reaches \(0.765\) \EERRC{}, while guarded \FEV{} reaches \(0.702\). ArtBase (\autoref{fig:ex_diagram}) illustrates the intended behavior: repairing the M:N relationships raises \EERRC{} from \(0.5\) to \(1.0\) without removing supported structure. In contrast, COMPANY shows a false rejection caused by unsupported extracted facts. More reliable grounding of those facts could therefore improve both verification and guard decisions.

\paragraph{Some EER constructs remain particularly difficult.}
The effect of refinement varies across EER constructs. Primary-key and M:N modeling often improve, whereas \(n\)-ary relationships regress for several models when valid higher-order relationships are replaced by binary ones. This suggests that refinement depends not only on whether the relevant fact is recovered, but also on how the model translates that fact into EER structure. Fact recovery, identification of relevant EER properties, and schema revision should therefore be treated as distinct sources of error.

\paragraph{Implications for text-to-EER system design.}
More broadly, our results suggest that text-to-EER generation may benefit from the kind of task decomposition used in other information-extraction and structured-prediction problems. Entity linking, for example, is commonly decomposed into mention detection, candidate generation, and entity disambiguation rather than treated as a single text-to-entity decision~\cite{shen2014entity,kolitsas2018end,zhang2026scaling}. Text-to-EER admits a similar decomposition: recovering schema-relevant facts, determining the EER properties implied by those facts, and representing them correctly in the schema. Our results show that making an intermediate representation explicit can improve performance, while also exposing a central limitation of decomposition: errors introduced at one stage propagate to subsequent stages. The challenge is therefore not simply to add more steps, but to identify intermediate representations that can themselves be verified against the source text.

\section{Conclusion}

Text-to-EER generation involves two distinct challenges: recovering schema-relevant facts from the input and representing those facts correctly using EER constructs. \TextEER{} evaluates these aspects separately, while \FEV{} shows that making recovered facts explicit can improve EER modeling correctness with comparatively small changes in structural recovery. The gains vary across models, however, and verification remains limited by errors in fact recovery, which determine which EER properties are subsequently examined. Together, \TextEER{} and \FEV{} provide a diagnostic evaluation framework for distinguishing failures in fact recovery from errors in EER modeling. 
Our results suggest that text-to-EER generation may benefit from explicit, verifiable intermediate representations rather than being treated as a single, monolithic end-to-end text-to-schema mapping.

Our independently authored evaluation set is small (\(N=54\)) and drawn from instructional sources, and we do not attempt to assess possible training-data contamination. The results should therefore be interpreted as diagnostic evidence rather than a model ranking. We release \TextEER{}, the evaluation code, and the prompts to support evaluation on additional models and corpora.

\bibliographystyle{ACM-Reference-Format}
\bibliography{ttd}

@article{chen1976entity,
  title={The Entity-Relationship Model: Toward a Unified View of Data},
  author={Chen, Peter Pin-Shan},
  journal={ACM Transactions on Database Systems},
  volume={1},
  number={1},
  pages={9--36},
  year={1976},
  publisher={ACM}
}

@book{elmasri2016fundamentals,
  title={Fundamentals of Database Systems},
  author={Elmasri, Ramez and Navathe, Shamkant B.},
  edition={7},
  year={2016},
  publisher={Pearson}
}

@book{silberschatz2019database,
  title={Database System Concepts},
  author={Silberschatz, Abraham and Korth, Henry F. and Sudarshan, S.},
  edition={7},
  year={2019},
  publisher={McGraw-Hill}
}

@book{ramakrishnan2000dbms,
  title={Database Management Systems},
  author={Ramakrishnan, Raghu and Gehrke, Johannes},
  edition={2},
  year={2000},
  publisher={McGraw-Hill}
}

@inproceedings{cai2013smatch,
  title={Smatch: An Evaluation Metric for Semantic Feature Structures},
  author={Cai, Shu and Knight, Kevin},
  booktitle={Proceedings of the 51st Annual Meeting of the Association for Computational Linguistics},
  pages={748--752},
  year={2013}
}

@article{bunke1997graph,
  title={On a Relation Between Graph Edit Distance and Maximum Common Subgraph},
  author={Bunke, Horst},
  journal={Pattern Recognition Letters},
  volume={18},
  number={8},
  pages={689--694},
  year={1997},
  publisher={Elsevier}
}

@inproceedings{wilson1987entity,
  title={Entity-Relationship Diagrams and English: An Analysis of Some Problems Encountered in a Database Design Course},
  author={Wilson, Judith D.},
  booktitle={Proceedings of the Eighteenth SIGCSE Technical Symposium on Computer Science Education},
  pages={26--30},
  year={1987},
  publisher={ACM},
  doi={10.1145/31726.31730}
}

@article{philip2007teaching,
  title={Teaching Database Modeling and Design: Areas of Confusion and Helpful Hints},
  author={Philip, George C.},
  journal={Journal of Information Technology Education: Research},
  volume={6},
  pages={481--497},
  year={2007},
  doi={10.28945/228}
}

@article{rosenthal2023modeling,
  title={Modeling Difficulties in Creating Conceptual Data Models},
  author={Rosenthal, Kristina and Strecker, Stefan and Snoeck, Monique},
  journal={Software and Systems Modeling},
  volume={22},
  pages={1005--1030},
  year={2023},
  doi={10.1007/s10270-022-01051-8}
}

@inproceedings{omar2004heuristic,
  title={Heuristic-Based Entity-Relationship Modelling Through Natural Language Processing},
  author={Omar, Nazlia and Hanna, J. R. Paul and McKevitt, Paul},
  booktitle={Proceedings of the Artificial Intelligence Association of Ireland Conference},
  pages={302--313},
  year={2004}
}

@inproceedings{javed2018iterative,
  title={Iterative Process for Generating {ER} Diagram from Unrestricted Requirements},
  author={Javed, Muhammad and Lin, Yuqing},
  booktitle={Proceedings of the 13th International Conference on Evaluation of Novel Approaches to Software Engineering},
  pages={192--204},
  year={2018},
  publisher={SCITEPRESS},
  doi={10.5220/0006778701920204}
}

@article{javed2021imer,
  title={{iMER}: Iterative Process of Entity Relationship and Business Process Model Extraction from the Requirements},
  author={Javed, Muhammad and Lin, Yuqing},
  journal={Information and Software Technology},
  volume={135},
  pages={106558},
  year={2021},
  doi={10.1016/j.infsof.2021.106558}
}

@inproceedings{yu2018spider,
  title={{Spider}: A Large-Scale Human-Labeled Dataset for Complex and Cross-Domain Semantic Parsing and Text-to-{SQL} Task},
  author={Yu, Tao and Zhang, Rui and Yang, Kai and Yasunaga, Michihiro and Wang, Dongxu and Li, Zifan and Ma, James and Li, Irene and Yao, Qingning and Roman, Shanelle and Zhang, Zilin and Radev, Dragomir},
  booktitle={Proceedings of the 2018 Conference on Empirical Methods in Natural Language Processing},
  pages={3911--3921},
  year={2018},
  publisher={Association for Computational Linguistics},
  doi={10.18653/v1/D18-1425}
}

@inproceedings{garg2026text2arch,
  title={{Text2Arch}: A Dataset for Generating Scientific Architecture Diagrams from Natural Language Descriptions},
  author={Garg, Shivank and Mittal, Sankalp and Gupta, Manish},
  booktitle={International Conference on Learning Representations},
  year={2026},
  url={https://openreview.net/forum?id=dHWtOTiceO}
}

@article{wang2025schemaagent,
  title={{Text2Schema}: Filling the Gap in Designing Database Table Structures based on Natural Language},
  author={Wang, Qin and Li, Youhuan and Feng, Yansong and Chen, Si and Li, Ziming and Zhang, Pan and Shi, Zhichao and Dou, Yuequn and Gao, Chuchu and Huang, Zebin and Si, Zihui and Chen, Yixuan and Sun, Zhaohai and Tang, Ke and Jin, Wenqiang},
  journal={arXiv preprint arXiv:2503.23886},
  year={2025},
  note={{SchemaAgent} multi-agent method; {RSchema} benchmark}
}

@article{salem2025schema,
  title={Generating database schema from requirement specification based on natural language processing and large language model},
  author={Salem, Nadia and Al-Tarawneh, Khawla and Hudaib, Amjad and Salem, Hamza and Tareef, Afaf and Salloum, Hadi and Mazzara, Manuel},
  journal={Computer Research and Modeling},
  volume={16},
  number={7},
  pages={1703--1713},
  year={2025},
  doi={10.20537/2076-7633-2025-16-7-1703-1713}
}

@inproceedings{menezes2025erd,
  title={Database Modeling Automation from Natural Language Requirements},
  author={Menezes, J{\'u}lia O. K. and Campelo, Claudio E. C.},
  booktitle={Proceedings of the 40th Brazilian Symposium on Data Bases},
  year={2025}
}

@inproceedings{mitra2026scribbledb,
  title={Generating Databases from Natural Language Specification},
  author={Mitra, Aviroop and Sanghi, Anupam},
  booktitle={Workshop on Synthetic Data Generation and Management for Building {AI} Systems ({SynthAI} '26)},
  year={2026},
  doi={10.1145/3814574.3816751}
}

@article{vyas2026dia,
  title={Data Intelligence Agents: Interpreting, Modeling, and Querying Enterprise Data via Autonomous Coding Agents},
  author={Vyas, Anoushka and Dhanuka, Aarushi and Pakazad, Sina Khoshfetrat and Ohlsson, Henrik},
  journal={arXiv preprint arXiv:2606.19319},
  year={2026}
}

@inproceedings{madaan2023selfrefine,
  title={Self-Refine: Iterative Refinement with Self-Feedback},
  author={Madaan, Aman and Tandon, Niket and Gupta, Prakhar and Hallinan, Skyler and Gao, Luyu and Wiegreffe, Sarah and Alon, Uri and Dziri, Nouha and Prabhumoye, Shrimai and Yang, Yiming and Gupta, Shashank and Majumder, Bodhisattwa Prasad and Hermann, Katherine and Welleck, Sean and Yazdanbakhsh, Amir and Clark, Peter},
  booktitle={Advances in Neural Information Processing Systems},
  year={2023}
}

@inproceedings{shinn2023reflexion,
  title={Reflexion: Language Agents with Verbal Reinforcement Learning},
  author={Shinn, Noah and Cassano, Federico and Gopinath, Ashwin and Narasimhan, Karthik and Yao, Shunyu},
  booktitle={Advances in Neural Information Processing Systems},
  year={2023}
}

@inproceedings{khattab2024dspy,
  title={{DSPy}: Compiling Declarative Language Model Calls into Self-Improving Pipelines},
  author={Khattab, Omar and Singhvi, Arnav and Maheswaran, Paridhi and Zhang, Zhiyang and Santhanam, Keshav and Vardhamanan, Sri and Haq, Saiful and Sharma, Ashutosh and Joshi, Thomas T. and Moazam, Hanna and Miller, Heather and Zaharia, Matei and Potts, Christopher},
  booktitle={Proceedings of the Twelfth International Conference on Learning Representations},
  year={2024}
}

@article{singhvi2024assertions,
  title={{DSPy} Assertions: Computational Constraints for Self-Refining Language Model Pipelines},
  author={Singhvi, Arnav and Shetty, Manish and Tan, Shangyin and Potts, Christopher and Sen, Koushik and Zaharia, Matei and Khattab, Omar},
  journal={arXiv preprint arXiv:2312.13382},
  year={2024}
}

@inproceedings{gou2024critic,
  title={{CRITIC}: Large Language Models Can Self-Correct with Tool-Interactive Critiquing},
  author={Gou, Zhibin and Shao, Zhihong and Gong, Yeyun and Shen, Yelong and Yang, Yujiu and Duan, Nan and Chen, Weizhu},
  booktitle={International Conference on Learning Representations},
  year={2024}
}

@article{ansari2026erunderstand,
  title={{ERUnderstand}: Evaluating Vision-Language Models on Structured {ER} Diagrams},
  author={Ansari, Ali and Mohammadi, Yasmin and Nili, Farnoush and Esmaeilkhani, Parsa and Latecki, Longin Jan and Dragut, Eduard},
  journal={arXiv preprint arXiv:2607.24707},
  year={2026}
}

@inproceedings{roy2023benchclamp,
  title={{BenchCLAMP}: A Benchmark for Evaluating Language Models on Syntactic and Semantic Parsing},
  author={Roy, Subhro and Thomson, Samuel and Chen, Tongfei and Shin, Richard and Pauls, Adam and Eisner, Jason and Van Durme, Benjamin},
  booktitle={Advances in Neural Information Processing Systems},
  year={2023}
}

@inproceedings{wang2023grammar,
  title={Grammar Prompting for Domain-Specific Language Generation with Large Language Models},
  author={Wang, Bailin and Wang, Zi and Wang, Xuezhi and Cao, Yuan and Saurous, Rif A. and Kim, Yoon},
  booktitle={Advances in Neural Information Processing Systems},
  year={2023}
}

@inproceedings{geng2023grammar,
  title={Grammar-Constrained Decoding for Structured {NLP} Tasks without Fine-Tuning},
  author={Geng, Saibo and Josifoski, Martin and Peyrard, Maxime and West, Robert},
  booktitle={Proceedings of the 2023 Conference on Empirical Methods in Natural Language Processing},
  pages={10932--10952},
  year={2023},
  publisher={Association for Computational Linguistics}
}

@inproceedings{scholak2021picard,
  title={{PICARD}: Parsing Incrementally for Constrained Auto-Regressive Decoding from Language Models},
  author={Scholak, Torsten and Schucher, Nathan and Bahdanau, Dzmitry},
  booktitle={Proceedings of the 2021 Conference on Empirical Methods in Natural Language Processing},
  pages={9895--9901},
  year={2021},
  publisher={Association for Computational Linguistics}
}

@book{thalheim2000entity,
  title={Entity-Relationship Modeling: Foundations of Database Technology},
  author={Thalheim, Bernhard},
  year={2000},
  publisher={Springer}
}

@inproceedings{sadia2025squid,
  title={{SQUiD}: Synthesizing Relational Databases from Unstructured Text},
  author={Sadia, Mushtari and Yang, Zhenning and Xiao, Yunming and Chen, Ang and Roy Chowdhury, Amrita},
  booktitle={Proceedings of the 2025 Conference on Empirical Methods in Natural Language Processing},
  pages={31987--32012},
  year={2025},
  address={Suzhou, China},
  publisher={Association for Computational Linguistics}
}

@inproceedings{shrimal2025parse,
  title={{PARSE}: {LLM} Driven Schema Optimization for Reliable Entity Extraction},
  author={Shrimal, Anubhav and Jain, Aryan and Chowdhury, Soumyajit and Yenigalla, Promod},
  booktitle={Proceedings of the 2025 Conference on Empirical Methods in Natural Language Processing: Industry Track},
  year={2025},
  publisher={Association for Computational Linguistics}
}

@article{oyewale2026ontoekg,
  title={{LLM}-Driven Ontology Construction for Enterprise Knowledge Graphs},
  author={Oyewale, Abdulsobur and Soru, Tommaso},
  journal={arXiv preprint arXiv:2602.01276},
  year={2026},
  note={OntoEKG}
}

@article{jin2025sysmbench,
  title={A System Model Generation Benchmark from Natural Language Requirements},
  author={Jin, Dongming and Jin, Zhi and Li, Linyu and Fang, Zheng and Li, Jia and Chen, Xiaohong and Luo, Yixing},
  journal={arXiv preprint arXiv:2508.03215},
  year={2025},
  note={SysMBench}
}

@article{zhang2025shex,
  title={Schema Generation for Large Knowledge Graphs Using Large Language Models},
  author={Zhang, Bohui and He, Yuan and Pintscher, Lydia and Merono-Penuela, Albert and Simperl, Elena},
  journal={arXiv preprint arXiv:2506.04512},
  year={2025}
}

@article{liang2025spt,
  title={Schema as Parameterized Tools for Universal Information Extraction},
  author={Liang, Sheng and Zhang, Yongyue and Wu, Yaxiong and Tang, Ruiming and Liu, Yong},
  journal={arXiv preprint arXiv:2506.01276},
  year={2025},
  note={SPT}
}

@article{huang2025omnistruct,
  title={{OmniStruct}: Universal Text-to-Structure Generation across Diverse Schemas},
  author={Huang, James Y. and Zhou, Wenxuan and Xu, Nan and Wang, Fei and Liu, Qin and Zhang, Sheng and Poon, Hoifung and Chen, Muhao},
  journal={arXiv preprint arXiv:2511.18335},
  year={2025}
}

@inproceedings{Wyss2001FastFDs,
  author    = {Catharine Wyss and Chris Giannella and Edward Robertson},
  title     = {FastFDs: A Heuristic-Driven, Depth-First Algorithm for Mining Functional Dependencies from Relation Instances Extended Abstract},
  booktitle = {Proceedings of the Third International Conference on Data Warehousing and Knowledge Discovery (DaWaK 2001)},
  series    = {Lecture Notes in Computer Science},
  volume    = {2114},
  pages     = {101--110},
  year      = {2001},
  doi       = {10.1007/3-540-44801-2_11}
}

@article{Liu2025SurveyText2SQL,
  author    = {Xinyu Liu and Shuyu Shen and Boyan Li and Peixian Ma and Runzhi Jiang and Yuxin Zhang and Ju Fan and Guoliang Li and Nan Tang and Yuyu Luo},
  title     = {A Survey of Text-to-SQL in the Era of LLMs: Where Are We, and Where Are We Going?},
  journal   = {IEEE Transactions on Knowledge and Data Engineering},
  year      = {2025},
  doi       = {10.1109/TKDE.2025.3539824}
}

@inproceedings{Hong2023MetaGPT,
  author    = {Sirui Hong and Mingchen Zhuge and Jiaqi Chen and Xiawu Zheng and Yuheng Cheng and Ceyao Zhang and Jinlin Wang and Zili Wang and Steven Ka Shing Yau and Zijuan Lin and Liyang Zhou and Chenyu Ran and Lingfeng Xiao and Chenglin Wu and J{\"u}rgen Schmidhuber},
  title     = {MetaGPT: Meta Programming for A Multi-Agent Collaborative Framework},
  booktitle = {International Conference on Learning Representations (ICLR)},
  year      = {2024}
}

@article{Wu2023AutoGen,
  author    = {Qingyun Wu and Gagan Bansal and Jieyu Zhang and Yiran Wu and Shaokun Zhang and Erkang Zhu and Beibin Li and Li Jiang and Xiaoyun Zhang and Chi Wang},
  title     = {AutoGen: Enabling Next-Gen LLM Applications via Multi-Agent Conversation Framework},
  journal   = {arXiv preprint arXiv:2308.08155},
  year      = {2023}
}

@inproceedings{Overmyer2001LIDA,
  author    = {Scott P. Overmyer and Benoit Lavoie and Owen Rambow},
  title     = {Conceptual Modeling through Linguistic Analysis Using {LIDA}},
  booktitle = {Proceedings of the 23rd International Conference on Software Engineering (ICSE)},
  pages     = {401--410},
  year      = {2001},
  doi       = {10.1109/ICSE.2001.919118}
}

@article{zhou2024dbot,
  author    = {Xuanhe Zhou and Guoliang Li and Zhaoyan Sun and Zhiyuan Liu and Weize Chen and Jianming Wu and Jiesi Liu and Ruohang Feng and Guoyang Zeng},
  title     = {{D-Bot}: Database Diagnosis System Using Large Language Models},
  journal   = {Proceedings of the VLDB Endowment},
  volume    = {17},
  number    = {11},
  pages     = {3214--3227},
  year      = {2024}
}

@article{shen2014entity,
  title={Entity linking with a knowledge base: Issues, techniques, and solutions},
  author={Shen, Wei and Wang, Jianyong and Han, Jiawei},
  journal={IEEE Transactions on Knowledge and Data Engineering},
  volume={27},
  number={2},
  pages={443--460},
  year={2014},
  publisher={IEEE}
}

@inproceedings{kolitsas2018end,
  title={End-to-end neural entity linking},
  author={Kolitsas, Nikolaos and Ganea, Octavian-Eugen and Hofmann, Thomas},
  booktitle={Proceedings of the 22nd conference on computational natural language learning},
  pages={519--529},
  year={2018}
}

@inproceedings{zhang2026scaling,
  title={Scaling Performance and Low-Resource Annotation with Many-Shot In-Context Learning for Named Entity Recognition},
  author={Zhang, Qi and Lan, Fangping and Caragea, Cornelia and Latecki, Longin Jan and Dragut, Eduard},
  booktitle={Findings of the Association for Computational Linguistics: ACL 2026},
  pages={28653--28673},
  year={2026}
}

@article{wilcoxon1945individual,
  title={Individual Comparisons by Ranking Methods},
  author={Wilcoxon, Frank},
  journal={Biometrics Bulletin},
  volume={1},
  number={6},
  pages={80--83},
  year={1945}
}

\end{document}